\documentclass[letterpaper,showpacs,aps,superscriptaddress]{revtex4-2}

\usepackage[utf8]{inputenc}
\usepackage[english]{babel}

\usepackage{latexsym}
\usepackage{amssymb}
\usepackage{amsmath}
\usepackage{float}
\usepackage{subcaption}
\usepackage{bm} 
\usepackage{tabularx}
\usepackage{graphicx}
\usepackage{epsfig}
\usepackage{hyperref}

\newcommand{\ket}[1]{\left| #1 \right\rangle}
\newcommand{\bk}[2]{\left\langle #1 | #2 \right\rangle}

\graphicspath{{images/}}

\usepackage{color}

\begin{document}


\title{Dynamical formation of bosonic cores in TOV Stars coupled to a massive complex scalar field}

\author{Elishah Candanosa}
\email{carlos.candanosa@correo.nucleares.unam.mx}
\affiliation{Instituto de Ciencias Nucleares, Universidad Nacional
Aut\'onoma de M\'exico, Circuito exterior C.U., A.P. 70-543, Ciudad de M\'exico 04510, M\'exico.}

\author{Miguel Alcubierre}
\email{malcubi@nucleares.unam.mx}
\affiliation{Instituto de Ciencias Nucleares, Universidad Nacional
Aut\'onoma de M\'exico, Circuito exterior C.U., A.P. 70-543, Ciudad de M\'exico 04510, M\'exico.}

\author{Matthew P. Smith}
\email{Matthew.Smith2@nottingham.ac.uk}
\affiliation{School of Mathematical Sciences, University of Nottingham, University Park, Nottingham NG7 2RD, United Kingdom.}
\affiliation{Nottingham Centre of Gravity, Nottingham NG7 2RD, United Kingdom.}


\date{\today}


\begin{abstract}
We present $3+1$ numerical relativity simulations in spherical symmetry of a TOV star accreting a gaussian shell of massive complex scalar field, modeling a bosonic dark matter environment. Under our fully non-linear evolutions, we prove that the scalar field invariably falls into the gravitational potential well of the star, forming a bosonic core, and that gravitational cooling plays a crucial role in the dynamics of the system, shedding the memory of its initial radial distribution. We also show that the late-time core amplitude scales linearly with the initial pulse width and amplitude, making the final boson number scale quadratically with these two parameters. At early times, prior to significant gravitational cooling, the core amplitude also scales linearly with the offset of the initial shell. We also show that the final quasi-stable configuration core's radial extent scales with the mass parameter of the scalar field as $1/m$ following the field's Compton wavelength, while its peak amplitudes scale as $m^{3/2}$. Lastly, we verified that the fundamental oscillation frequencies of the final fermion-boson system become synchronized and proved that the oscillation frequencies of the real and imaginary parts of the scalar field scale linearly with $m$.
\end{abstract}




\maketitle

\section{Introduction}
\label{sec01:intro}

The existence of fundamental scalar fields in nature is a ubiquitous feature of various extensions to the Standard Model of particle physics. As it is well known, massive complex scalar fields minimally coupled to gravity can form self-gravitating compact objects known as boson stars, initially proposed by Kaup, and Ruffini and Bonazzola in the late 60's~\cite{Kaup:1968, Ruffini:1969}. Over the past decades, these objects have been extensively studied as self-consistent solutions to the Einstein--Klein--Gordon equations, with recent research expanding to include self-interacting potentials \cite{Colpi:1986}, vector fields (Proca stars) \cite{Brito:2016}, spinor fields (Dirac stars)~\cite{Finster1999}, and mixed-matter configurations (for a detailed review see~\cite{Liebling_2023,JETZER1992163,Schunck_2003,Visinelli_2021}).

This specific field of study has direct astrophysical motivations, as complex bosonic fields have been considered as candidates for ultralight dark matter \cite{Matos:1999et,Ferreira_2021,Matos:2024, Hu:2000,Marsh_2016,Hui:2017,Hui_2021, Matos_2000,Arvanitaki:2010}, and even black hole mimickers \cite{Liebling_2023,Cardoso_2019}. As dark matter is pervasive in galactic environments \cite{Rubin:1978}, it is bound to interact gravitationally with standard baryonic objects, including compact objects such as neutron stars or white dwarfs, giving birth to gravitationally coupled admixed fermion-boson systems as those studied recently in~\cite{Lazarte:2025,ELLIS2018607,Bezares:2019,Emma:2022,Giangrandi_2023,Jockel_2024,DiGiovanni:2022,Gleason:2022,Karkevandi:2022,Sanchis:2022,Ruter:2023,bauswein:2023,Leung_2019,Chan_2023}. Understanding the dynamics of such mixed fermion-boson systems is vital, as the presence of a bosonic core can significantly alter the observable properties of the host star \cite{Baiotti_2019}, including its mass-radius ratio~\cite{Di_Giovanni_2022_new}, tidal deformability~\cite{molla2026influencefermionicdarkmatter, Diedrichs_2023}, and characteristic oscillation frequencies~\cite{Lazarte:2025}. This is particularly interesting, since shifts in the stellar oscillation spectrum could in principle be probed through gravitational-wave astro-seismology~\cite{Andersson:1998}, where even though purely radial modes do not radiate gravitational waves, they can couple nonlinearly to non-axisymmetric modes, as would be the case in post-merger remnants~\cite{Stergioulas:2011}

The dynamical evolution of a scalar field accreting onto a neutron star is a highly non-linear process. Previous studies have extensively analyzed the stationary configurations of fermion-boson admixed stars, their linear and nonlinear dynamical stability, and their formation mechanisms~\cite{Henriques:1989, Henriques:1990a, Henriques:1990b, ValdezAlvarado:2013, Brito:2015, Brito:2016a, DiGiovanni:2020, ValdezAlvarado:2020, DiGiovanni:2021, Nyhan:2022, Mourelle:2024}. Recently, it was shown that such mixed systems can exhibit gravitational synchronization, where the fermionic fluid and the bosonic field oscillate with shared, persistent frequencies~\cite{Lazarte:2025}, extending earlier results for real scalar fields~\cite{Brito:2015, Brito:2016a}. Additionally, it is known that scalar fields can settle into quasi-stationary configurations by radiating away excess kinetic energy through a mechanism known as gravitational cooling~\cite{Seidel:1994,DiGiovanni:2018_new}. These configurations, however, need not be static: they may very well keep oscillating in time \cite{Seidel:1991}, to the extent of doing so even with several frequencies at once \cite{Choptuik:2019}, motivating a frequency analysis of the resulting bosonic core similar to the one performed in~\cite{Lazarte:2025}.

Nevertheless a quantitative study of the influence of general macroscopic geometric properties of an initial dark matter cloud, as in an off-centered accretion event, on the final properties of the bosonic core remains largely unexplored. In this work we present long-term 3+1 numerical relativity simulations of a neutron star, modelled as a Tolman--Oppenheimer--Volkoff (TOV) initial solution, admixed with an accreting massive complex scalar field in spherical symmetry. We model the dark matter accretion halo as an off-centered initial Gaussian shell freely falling into the star's gravitational potential well. By performing fully non-linear evolutions, we demonstrate that the system invariably forms a quasi-stable bosonic core, in addition to showing that gravitational cooling plays a crucial role in this process, allowing the system to completely shed the memory of its initial spatial macroscopic profile. Furthermore, we are able to extract theoretical and numerical scaling laws for the core's radial extent (scaling as $1/m$) and its peak amplitudes (scaling as $m^{3/2}$), and confirm the linear mass scaling of the synchronization frequencies, a result already found in~\cite{Lazarte:2025}. Finally, we deduced the approximate geometrical scaling laws of the core's amplitude and boson number with respect to the initial pulse width, amplitude, and offset, both at early times and in the late-time quasi-stationary regime.

This paper is organized as follows: In Section \ref{sec02:Equations} we present the 3+1 decomposition of the Einstein--Klein--Gordon--Euler system, starting from the action and field equations, and we particularize the system of equations to the case of spherical symmetry.  Section \ref{sec:initialdata} then presents the construction of the initial data for our simulations. The results of our numerical simulations are presented in detail in Section \ref{sec:numresults}. In particular, we explain our numerical methods and our grid setup in subsection \ref{methodsgrid}, some important checks for our hydrodynamics code in subsection \ref{withoutcf}, an overview of the interaction between our TOV star model and complex off-centered scalar fields in subsection \ref{withcf}, proof of gravitational coupling between them by means of Fourier analysis in subsection \ref{Fourier}, the possibility of forming bosonic cores with off-centered scalar field distributions in subsection \ref{Core_Formation}, and the actual impact that the geometric properties of the initial profile of the scalar field have on the final bosonic core configuration in subsection \ref{Geo_Influence}. We conclude in Section \ref{conclusions}.

Throughout this manuscript, we will use units such that $G=c=M_\odot=\hbar=1$ (we refer the reader to the appendix~\ref{sec:Unit_Conversions} to see the equivalence in the International System of Units), and we will adopt the spacetime signature $(-,+,+,+)$.


\section{The Einstein--Klein--Gordon--Euler system}
\label{sec02:Equations}

\subsection{Action and field equations}\label{sec:Action}

We consider a self-gravitating system composed of a perfect fluid modeling a TOV star, plus a massive complex scalar field minimally coupled to gravity (as opposed to WIMP's interacting weakly \cite{Feng_2023}), where the dynamics of the system is governed by the Einstein--Klein--Gordon--Euler equations, derived from the following total action:
\begin{equation}
S = \int \left[ \frac{R}{16\pi} + L_{\text{fluid}} + L_{\phi} \right] \sqrt{-g} \:  d^4 x \; ,
\end{equation}
where $g$ is the determinant of the spacetime metric, $R$ is the Ricci scalar, $L_{\text{fluid}}$ is the Lagrangian of the perfect fluid, and $L_{\phi}$ is the Lagrangian of the complex scalar field $\phi$. The scalar field Lagrangian is given as follows:
\begin{equation}
L_{\phi} = - \frac{1}{2} \left[ g^{\mu\nu} \nabla_\mu \bar{\phi} \nabla_\nu \phi + V(|\phi|^2) \right] \; ,
\end{equation}
where the overbar denotes the complex conjugate and $V(|\phi|^2)$ denotes the scalar potential. For this work, we will consider a free massive boson field with $V(|\phi|^2) = m^2 |\phi|^2$, where $m$ corresponds to the mass parameter of the field.  Note we are taking $\hbar=1$, making the boson mass take the units $m=1\sim 1.3363\times 10^{-10}~\text{eV} /c^2$ (see appendix \ref{sec:Unit_Conversions} for reference), sitting within the Ultra Light Dark Matter Range ($10^{-24} \text{eV}/c^2 < m < \text{eV}/c^2$) \cite{Ferreira_2021}.

On the other hand, the Lagrangian of the perfect fluid takes the simple form \cite{Faraoni_2009}:
\begin{equation}
{L}_{\text{fluid}} = p \; ,
\end{equation}
where $p$ is the isotropic pressure of the fluid in the comoving frame of each fluid element. The variation of the action with respect to the spacetime metric $g_{\mu\nu}$ yields the standard Einstein field equations:
\begin{equation}
R_{\mu\nu} - \frac{1}{2}g_{\mu\nu}R = 8 \pi T_{\mu\nu} \; ,
\end{equation}
where $T_{\mu\nu}$ is the total covariant stress-energy tensor of the matter fields, defined as the sum of the fluid and scalar field contributions, $T_{\mu\nu} = T_{\mu\nu}^{\text{fluid}} + T_{\mu\nu}^{\phi}$. In particular, we have for the fluid:
\begin{equation}
T_{\mu\nu}^{\text{fluid}} = (\rho_0 h) u_\mu u_\nu + p g_{\mu\nu} \; ,
\end{equation}
where $\rho_0$ is the proper rest-mass density, $u^\mu$ is the fluid's 4-velocity, and $h = 1 + \epsilon + p/\rho_0$ is the specific enthalpy, with $\epsilon$ being the specific internal energy. On the other hand, the stress-energy tensor for the scalar field takes the form:
\begin{equation}
T_{\mu\nu}^{\phi} = \frac{1}{2} \left( \nabla_\mu \bar{\phi} \nabla_\nu \phi + \nabla_\nu \bar{\phi} \nabla_\mu \phi \right) - \frac{1}{2} g_{\mu\nu} \left( \nabla^\lambda \bar{\phi} \nabla_\lambda \phi + V(|\phi|^2) \right) \; .
\end{equation}
Varying the action with respect to the scalar field results in the Klein--Gordon equation:
\begin{equation}
\nabla_\mu \nabla^\mu \phi - m^2 \phi = 0 \; .
\end{equation}

We are still missing the evolution equation for the fluid, but we will leave their discussion for section~\ref{sec:hydro} below.


\subsection{The 3+1 formalism in spherical symmetry}
\label{sec:3+1Formalism}

We will work under the 3+1 framework of General Relativity, which assumes that given a globally hyperbolic spacetime with a defined pseudo-riemannian metric $(M,\bm{g})$, one can foliate it with Cauchy hypersurfaces $\Sigma_t$ represented by the level sets of a scalar time function $t:M\to \mathbb{R}$, leading to the standard Arnowitt--Deser--Misner (ADM) equations (see, for example,~\cite{wald1984general,alcubierre2008}). Additionally, by introducing auxiliary variables, one can modify the ADM equations to construct another formalism that is better adapted to stable and long-term numerical simulations, known as the Baumgarte--Shapiro--Shibata--Nakamura (BSSN) formalism~\cite{alcubierre2008, baumgarte2010numerical}. In particular, using the usual convention where latin indices run over $i\in\{1,2,3\}$ and greek indices over $\mu\in \{0,1,2,3\}$, the line element of such a spacetime will be given by:
\begin{equation}
ds^2 = \left( -\alpha^2 +\beta_i \beta^i \right) dt^2 + 2 \beta_i dx^i dt
+ \gamma_{ij} dx^i dx^j \; ,
\end{equation}
where $\gamma_{ij}$ is the induced metric on the spacelike hypersurfaces $\Sigma_t$, $\beta_i$ is the shift vector that represents spatial coordinate changes between the hypersurfaces (where indices are raised and lowered using the induced metric), and $\alpha$ is the lapse function that measures the proper time elapsed between hypersurfaces.

In the 3+1 formalism, the stress-energy tensor $T_{\mu\nu}$ is projected with respect to the Eulerian observers moving in the normal direction to the spatial hypersurfaces with 4-velocity $n^\mu = (1/\alpha, -\beta^i/\alpha)$. This yields the total energy density $\rho = n^\mu n^\nu T_{\mu\nu}$, the momentum density $j_i = -\gamma_i^\mu n^\nu T_{\mu\nu}$, and the spatial stress tensor $S_{ij} = \gamma_i^\mu \gamma_j^\nu T_{\mu\nu}$. Applying these projections to the scalar field and perfect fluid allows us to express their respective energy densities, $\rho_\phi$ and $\rho_{\text{fluid}}$, entirely in terms of 3+1 variables, with the total energy density acting as the source for the Hamiltonian constraint being $\rho = \rho_{\text{fluid}} + \rho_{\phi}$.

In the present work, we will also restrict ourselves to the case of spherical symmetry in spherical coordinates $(r,\theta,\varphi)$, and will always consider a vanishing shift vector. Our line element will then take the form~\cite{alcubierre2008}:
\begin{equation}
ds^2 = - \alpha(r,t)^2 dt^2 + \psi(r,t)^4 \left( A(r,t) dr^2 + B(r,t )r^2 d\Omega^2 \right) \; ,
\end{equation}
where $d\Omega^2=d\theta^2+\sin^2\theta d\varphi^2$ is the standard solid angle element, $\psi(r,t)$ a conformal factor, and $A(r,t)$, $B(r,t)$ conformal metric functions such that $A B^2 = 1$ (for a discussion of the BSSN formalism in curvilinear coordinates, and in particular in spherical symmetry, see~\cite{alcubierre2011formulations}).


\subsection{Complex scalar field dynamics}
\label{sec:scalarfield}

As previously stated, the evolution of the massive complex scalar field is governed by the Klein--Gordon equation:
\begin{equation}
\nabla_\mu \nabla^\mu \phi - m^2 \: \phi = 0 \; .
\end{equation}
In what follows, we will restrict ourselves to the case of spherical symmetry. Additionally, in order to reduce the equation  above to a system of first-order equations, we will introduce two auxiliary variables: the spatial gradient $\xi := \partial_r \phi$, and the conjugate momentum:
\begin{equation}\label{momento}
\pi :=n^\mu \partial_\mu \phi= \frac{1}{\alpha} \left( \partial_t \phi - \beta^r \partial_r \phi \right) \; .
\end{equation}
Note that, in the following, we will in fact always take $\beta^r=0$. By substituting these auxiliary variables into the Klein--Gordon equation, the second-order equation decomposes into a set of three coupled, first-order evolution equations, as shown below. 

The evolution of the field amplitude $\phi$ trivially follows from the definition of the conjugate momentum:
\begin{equation}\label{phi_evolution}
\partial_t \phi = \alpha \pi \; .
\end{equation}
On the other hand, the evolution of the spatial gradient $\xi$ is obtained taking advantage of the fact that $\partial_t \partial_r \phi = \partial_r \partial_t \phi$, producing from equation \ref{phi_evolution}:
\begin{equation}
\partial_t \xi = \partial_r (\alpha \pi) = \alpha \partial_r \pi + \pi \partial_r \alpha \; .
\end{equation}
Finally, the evolution equation for the conjugate momentum $\pi$ is derived from the Klein--Gordon equation itself. By expanding the covariant d'Alembertian in spherical symmetry (parameterized by the lapse function $\alpha$, the conformal factor $\psi$, and the radial and angular metric functions $A$ and $B$), the equation takes the explicit form:
\begin{equation}
\partial_t \pi = \frac{\alpha}{A \psi^4} \left[ \partial_r \xi + \xi \left( \frac{2}{r}
- \frac{\partial_r A}{2A} + \frac{\partial_r B}{B} + 2 \: \frac{\partial_r \psi}{\psi} \right) \right]
+ \frac{\xi \: \partial_r \alpha}{A \psi^4} + \alpha K \pi - \alpha m^2 \phi \; ,
\end{equation}
where $K$ is the trace of the extrinsic curvature of the spatial hypersurfaces, $K = {K^m}_m$. Since the scalar field is complex, this identical set of equations is numerically solved independently for both its real $\phi_R$ and imaginary $\phi_I$ components.


\subsection{Relativistic hydrodynamics}
\label{sec:hydro}

In general, the fluid is described by three conserved macroscopic variables measured with respect to the Eulerian observers, which correspond to the rest-mass energy density of the fluid $D$, the radial covariant momentum density $S_r$, and the difference between the total energy density and the rest-mass energy density $E$, respectively.  In terms of the fluid rest-mass density $\rho_0$, pressure $p$, and 4-velocity $u^\mu$, also known as the ``primitive variables", the conserved variables are defined as:
\begin{eqnarray}
D &:=& \rho_0 W \; , \\
E &:=& \rho_0 h W^2 - p - D \; , \\
S_r &:=& \rho_0 h W^2 v_r \; ,
\end{eqnarray}
where $h$ is the specific enthalpy defined before, $v_r = g_{rr} v^r = A \psi^4 (u^r/\alpha u^0)$ is the covariant radial component of the fluid velocity, and $W$ is the Lorentz factor given by:
\begin{equation}
W = 1 / \sqrt{1 - v_r v^r} = 1 / \sqrt{1 - A \psi^4 (v^r)^2} \; .
\end{equation}
Notice, in particular, that from the expression for $E$ above we may solve for the enthalpy $h$:
\begin{equation}
h = \frac{E + p + D}{D W} \; ,
\end{equation}
so that the specific internal energy  $\epsilon$ can be recovered as:
\begin{equation}
\epsilon = h - 1 - \frac{p}{\rho_0} = \frac{E + D (1-W) + p (1 -W^2)}{D W} \; .
\end{equation}

The evolution equations in the 3+1 formalism for the conserved variables $(D,S_r,E)$ take the form (for a detailed discussion and derivation of these equations, see {\em e.g.}~\cite{alcubierre2008}) :
\begin{eqnarray}
\partial_t D &=& - \partial_r \left( \alpha v^r D \right) + \alpha K D 
- \alpha v^r D \: \partial_r (\ln \sqrt{\gamma}) \; , \\
\partial_t S_r &=& - \partial_r \left[ \alpha (v^r S_r + p) \right] + \alpha K S_r
- \alpha v^r S_r \left[ \frac{\partial_r B}{B} + 4 \: \partial_r \ln \psi
+ \frac{2}{r} \right] - \left( E + D \right) \: \partial_r \alpha \; , \\
\partial_t E &=& - \partial_r \left[ \alpha v^r (E + p) \right] + \alpha K (E + p) \\
&+& (E + p + D) \left[ \alpha (v^r)^2 A \psi^{4} \left( K^r_r + \frac{K}{3} \right) - v^r \partial_r \alpha \right] - \alpha v^r \left( E + p \right) \: \partial_r (\ln \sqrt{\gamma}) \; ,
\end{eqnarray}
where here $\gamma$ is the determinant of the space metric, and $K^r_r$ is the mixed radial component of the extrinsic curvature tensor. The formalism just described is commonly known in the literature as the ``Valencia'' formulation of general relativistic hydrodynamics (restricted to spherical symmetry in this case), first introduced by Banyuls et al. in 1997~\cite{Banyuls97}.

Lastly, in order to close the system we will always consider an ideal gas equation of state (EoS) of the form \mbox{$p = (\Gamma - 1) \rho_0 \epsilon$}, with $\Gamma$ the adiabatic index. Throughout this whole work, we will set $\Gamma=2$.

At each step of the evolution, the primitive variables $(\rho_0,p,v^r,\epsilon)$ are recovered in terms of the conserved quantities $(D,S_r,E)$ using a standard non-linear root-finding algorithm.


\subsection{Matter terms}

We still require explicit expressions for the energy density $\rho$, momentum density $j^r$, and stress-energy tensor $S_{ij}$ that appear in the 3+1 Einstein evolution equations. Specifically, for the case of spherical symmetry, it turns out to be more convenient to use the mixed components of the stress tensor $S^r_r$ and $S^\theta_\theta=S^\varphi_\varphi$.

For the perfect fluid, assuming a fluid radial Eulerian velocity $v^r$ with Lorentz factor $W = 1/\sqrt{1 - \gamma_{rr}(v^r)^2}$, the projections of the stress-energy tensor given in section \ref{sec:3+1Formalism} are given by:
\begin{align}
\rho_{\text{fluid}} &= \rho_0 h W^2 - p = E + D \; , \\
{j^r}_{\text{fluid}} &= \rho_0 h W^2 v^r = S^r \; , \\
(S^r_r)_{\text{fluid}} &= \rho_0 h W^2 (v_r v^r) + p = v^r S_r + p \; ,\\
(S^\theta_\theta)_{\text{fluid}} &= p \; .
\end{align}

On the other hand, for the massive complex scalar field, substituting the auxiliary variables $\pi$ and $\xi$ into the stress-energy tensor, and evaluating the contractions using the physical spatial metric, yields:
\begin{align}
\rho_\phi &= \frac{1}{2} \left( \pi_R^2 + \pi_I^2 \right) + \frac{1}{2A\psi^4} \left( \xi_R^2 + \xi_I^2 \right) + V(|\phi|^2) \; , \\
{j^r}_\phi &= - \frac{1}{A\psi^4} \left( \pi_R \xi_R + \pi_I \xi_I \right)\; , \\
(S^r_r)_\phi &= \frac{1}{2} \left( \pi_R^2 + \pi_I^2 \right) + \frac{1}{2A\psi^4} \left( \xi_R^2 + \xi_I^2 \right) - V(|\phi|^2) \; , \\
(S^\theta_\theta)_\phi &= \frac{1}{2} \left( \pi_R^2 + \pi_I^2 \right) - \frac{1}{2A\psi^4} \left( \xi_R^2 + \xi_I^2 \right) - V(|\phi|^2) \; ,
\end{align}
where the subscripts $R$ and $I$ denote the real and imaginary components of the respective quantities. The total macroscopic sources of the BSSN equations and constraints are then $\rho = \rho_{\text{fluid}} + \rho_\phi$, $j^r = {j^r}_{\text{fluid}} + {j^r}_\phi$, and \mbox{$S^i_i = (S^i_i)_{\text{fluid}} + (S^i_i)_\phi$}.


\section{Initial data construction}
\label{sec:initialdata}

The initial data is always calculated sequentially.  We start by finding the initial data for a Tolman--Oppenheimer--Volkoff (TOV) star with no scalar field. In order to do this, we write our metric in spherical symmetry using the areal radius as:
\begin{equation}
ds^2 = - \alpha^2 dt^2 + A dr^2 + r^2d \Omega^2 \; ,
\end{equation}
in other words, at $t=0$ we take $\psi=B=1$. We also assume that the spacetime is momentarily static so that the extrinsic curvature vanishes, $K_{ij}=0$, and that the fluid is initially at rest. The Hamiltonian constraint then takes the form:
\begin{equation}
\frac{dA}{dr} = A \left( \frac{1-A}{r} + 8 \pi r A \rho \right) \; ,
\label{eq:dA/dr}
\end{equation}
with $\rho$ the total energy density of the fluid, given by $\rho = \rho_0 (1 + \epsilon)$, where $\rho_0$ is the rest mass-energy density and $\epsilon$ is the specific internal energy. On the other hand, from the standard TOV equations, one has the following equation for the pressure $p$:
\begin{equation}
\frac{dp}{dr} = - \frac{(\rho + p) (m/r^2 + 4 \pi r p)}{1-2 m/r} \; ,
\end{equation}
where $m(r)$ is the so-called ``mass function'' defined in terms of the radial metric $A(r)$ as:
\begin{equation}
m(r) := \frac{r}{2} \left[ 1 - \frac{1}{A(r)} \right] \; .
\end{equation}
In order to solve for this system, we model the fluid using a polytropic equation of state $p = \kappa \rho_0^\Gamma$, with $\Gamma$ being, again, the adiabatic index. This in turn can be shown to imply that the specific internal energy $\epsilon$ is given by:
\begin{equation}
\epsilon = \frac{\kappa}{(\Gamma-1)} \: \rho_0^{\Gamma-1} \; .
\label{eq:epsilon}
\end{equation}
Substituting this into the equation for $p(r)$ we find:
\begin{equation}
\frac{d \rho_0}{dr} = - \rho_0 \left( \frac{\rho_0^{1-\Gamma}}{\kappa} + \frac{\Gamma}{\Gamma-1}
\right) \frac{\left( m/r^2 + 4 \pi r \kappa \rho_0^\Gamma \right)}{\Gamma (1 - 2 m/r)} \; .
\label{eq:drho0/dr}
\end{equation}
We solve the coupled equations \eqref{eq:dA/dr} and~\eqref{eq:drho0/dr} for $A(r)$ and $\rho_0(r)$ using a standard fourth order Runge--Kutta method. Once we have a solution for $A$ and $\rho_0$, we recover the specific internal energy $\epsilon$ from~\eqref{eq:epsilon}. Finally, we find the lapse function $\alpha$ by solving the maximal slicing condition, which in our case reduces to:
\begin{equation}
\frac{d^2 \alpha}{dr^2} - \frac{d \alpha}{dr} \left( \frac{1}{2A} \frac{dA}{dr} - \frac{2}{r} \right) 
- 4 \pi \alpha A \left( \rho + S \right) = 0 \; ,
\end{equation}
where $\rho = \rho_0 ( 1 + \epsilon)$ is the total energy density, and $S$ is the trace of the spatial stress tensor which, for a fluid at rest, is given by $S=3p$.

In the subsequent sections, we will always take $\Gamma = 2$ (for both the polytropic and ideal gas EoS's), a polytropic constant $K = 100$, and the central density of the star is set to $\rho_c = 0.00128$, which results in a TOV star with a mass of $M=1.4$ and a radius of $R=9.58$.

Once the initial data for the star is obtained, a complex scalar field pulse is superimposed, the initial spatial profile of which is chosen to be:
\begin{equation}
\phi_0(r) = A_\Phi \exp[-(r-r_0)^2/s_0^2] \; ,
\end{equation}
with $(A_\phi,r_0,s_0)$ parameters to be fixed for each simulation (observe the imaginary part of the initial scalar field is set to $0$).  However, notice that once we do this we are changing the energy content of the spacetime under study. Consequently, in order to have consistent initial data, we solve again for the metric function $A(r)$ while keeping the fluid fixed.  This is done by solving the Hamiltonian constraint again~\eqref{eq:dA/dr}, but now taking the total energy density $\rho$ as the sum of the fluid and scalar field contributions, $\rho = \rho_{\text{fluid}} + \rho_\phi$, with $\rho_{\text{fluid}} = \rho_0 ( 1 + \epsilon )$ as before.

We will also assume that at $t=0$ the real part of the scalar field time derivative vanishes, $\pi_R(r)=0$, while the imaginary part does not and is set to $\pi_I(r)|_{t=0}=\omega \phi_0(r)$, with $\omega$ a real constant which can be thought of as an initial oscillation frequency. This ensures that the imaginary part of the scalar field will be excited with something resembling a harmonic oscillation, while at the same time guaranteeing that at $t=0$ the momentum flux of the scalar field vanishes so that the momentum constraint is satisfied trivially.
The initial energy density for the scalar field is then given by:
\begin{equation}
\rho_\phi = \frac{1}{2 A} \left( \xi_R^2 + \xi_I^2 \right)+\frac{1}{2}\pi_I^2 + V(|\phi|^2) \; .
\end{equation}

For the present work, all parameters defining the initial data for the scalar field will be varied in order to assess their impact in the dynamics of the physical system under consideration, but we will always set $\omega=m$, with $m$ the boson mass parameter.


\section{Numerical results}\label{sec:numresults}


\subsection{Numerical methods and grid setup}
\label{methodsgrid}

The entire system of evolution equations for the fluid, complex scalar field, and spacetime geometry, is integrated in time using a method of lines with a fourth order Runge--Kutta time integrator. For the spacetime and scalar field variables, the spatial derivatives are computed using standard fourth-order centered finite differences~\cite{izaac2018computational}. On the other hand, for the hydrodynamics sector we use a flux limiter numerical scheme with a monotonicity preserving 5th-order reconstruction algorithm (MP5)~\cite{M_sta_2013}. In regions where the fluid density is very small (outside the star) we use an artificial atmosphere set at a threshold of $3 \times 10^{-6}$.

Unless otherwise stated, in  all our simulations we use a spatial resolution of $\Delta r = 0.02$, with a Courant factor of $0.5$, so that $\Delta t = \Delta r /2$. The outer boundary is pushed to a sufficiently large distance $R_{max} = 60$ (corresponding to six times the radius of the star), or $88.62~{\rm km}$ in SI units. We evolve the system for $10^7$ time steps (corresponding to a total evolution time of $T=10^5$, or $T \sim 0.49~{\rm s}$ in SI units).

At the boundaries, we use simple outgoing wave boundary conditions for the scalar field of the form:
\begin{equation}
\partial_t \pi_{R,I} = - \left( \partial_r \pi_{R,I} + \pi_{R,I} /r\right) \; .
\end{equation}
Notice that we only apply this boundary condition to $\pi=\partial_t \phi / \alpha$, while leaving $\phi$ and $\xi=\partial_r \phi$ to evolve freely all the way to the boundary (using one-sided differences when needed). On the other hand, for the geometric variables we use constraint preserving boundary conditions as described in~\cite{Alcubierre_2015}. We do not need to apply any outer boundary conditions to the fluid variables as that region is covered by the artificial atmosphere.


\subsection{TOV star without a complex scalar field}\label{withoutcf}

\begin{figure}
    \centering
    \includegraphics[width=0.6\linewidth]{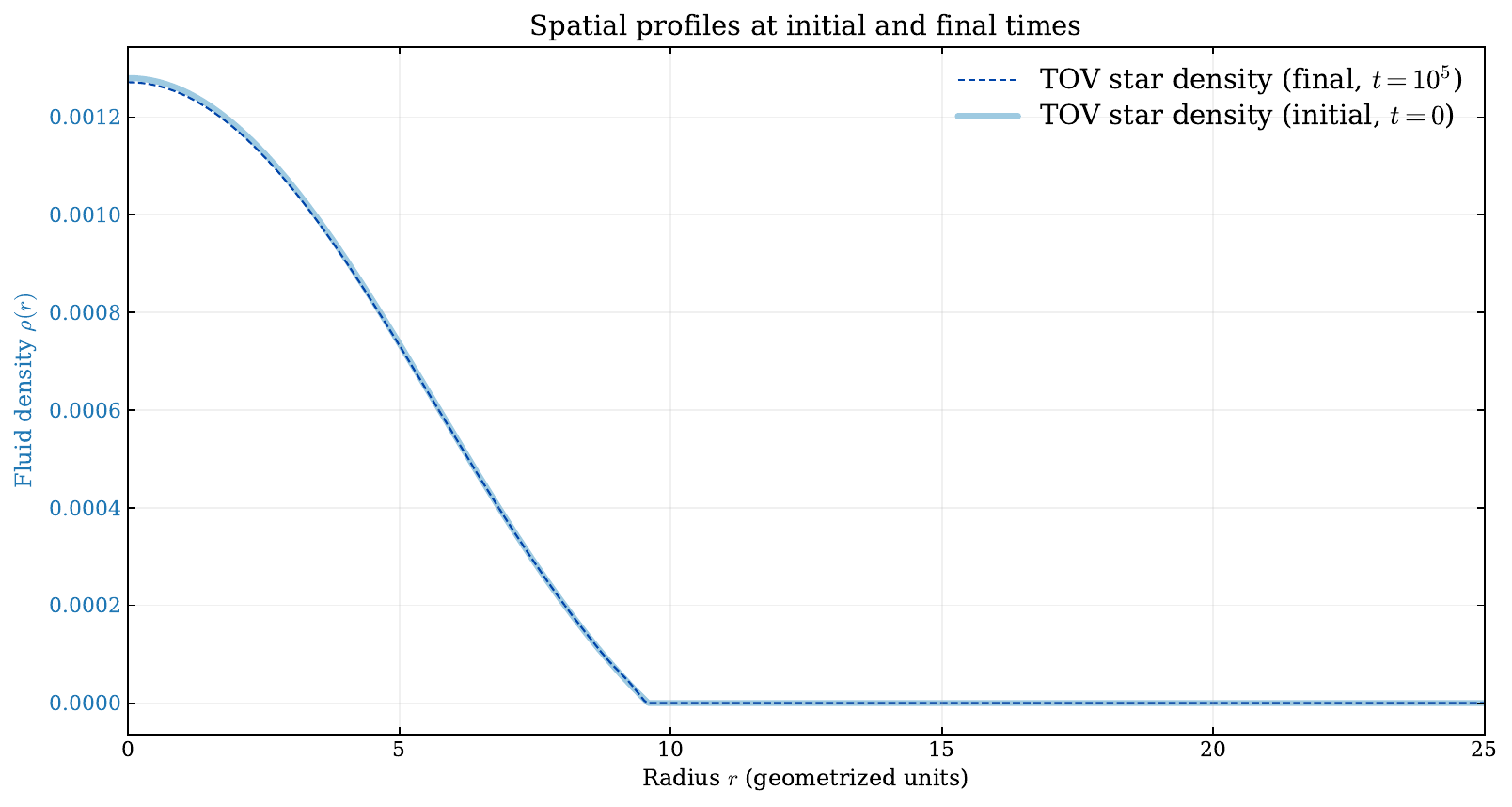}
    \caption{TOV star initial and final profiles using $\rho_c=1.28\times 10^{-3}$, $\Gamma=2$ and $K=100$.}
    \label{Initial_Final_Profiles}
\end{figure}

As mentioned before, in this work we will consider a TOV star with central density $\rho_c=1.28\times 10^{-3}$, adiabatic index $\Gamma=2$, and polytropic constant $K=100$, leading to a star with total mass and radius of $M \sim 1.4$ and $R\sim 9.6$, respectively, corresponding to the standard case used in~\cite{Font:1999, Font:2002}. Figure~\ref{Initial_Final_Profiles} shows the initial ($t=0$) and final ($t=10^5$) density profiles as a function of radius $r$ for the numerical evolution of such a TOV star without any complex scalar field added, in full General Relativity. As expected, the profile barely changes, as the TOV star was already an equilibrium solution, and the only small alterations come from numerical errors. We have also performed a Fourier analysis of the central density of the star under the aforementioned numerical-error perturbation.

\begin{figure}
    \centering
    \includegraphics[width=0.6\linewidth]{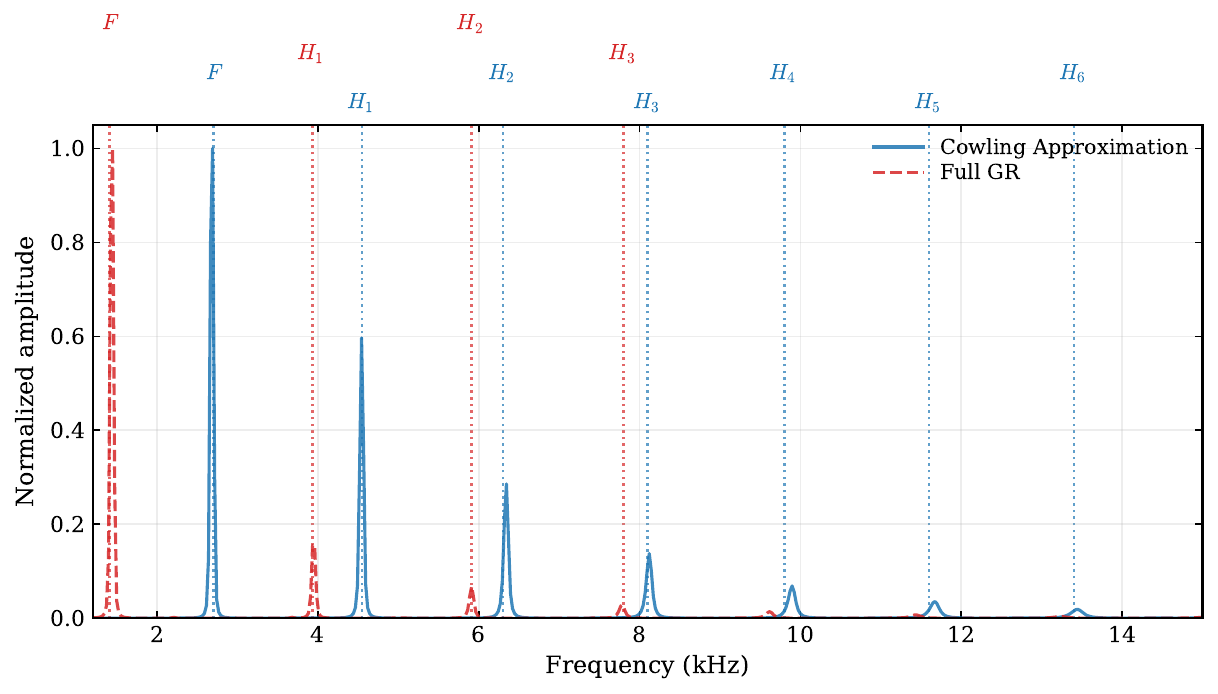}
    \caption{Fourier transform of the central value of the density for a TOV star with $\rho_c=1.28\times 10^{-3}$, $\Gamma=2$ and $K=100$ under both the Cowling approximation (blue) and in full GR (red). The dotted vertical lines correspond to the expected frequencies as given in Ref.~\cite{Font:2002}.}
    \label{fig:Fourier_of_NS_alone}
\end{figure}

Figure~\ref{fig:Fourier_of_NS_alone} shows the result of this Fourier analysis considering both a Cowling approximation (static spacetime) and a full non-linear GR simulation with a dynamical spacetime. Notice the excellent correspondence between the expected frequencies as given in Ref.~\cite{Font:2002} and those obtained with our code. The fact that the full GR frequencies shift to the left when compared to those using the Cowling approximation, and that such a shift decreases as we move to higher frequencies, is precisely as expected~\cite{Sotani:2020}. All these results show that our code is capable of evolving a TOV star in a robust and stable way for long times, and also that the star oscillations induced by the small numerical error have the expected frequencies.

\subsection{Star configurations with a complex scalar field}\label{withcf}

We will now consider the same TOV star as before, but in this case adding a complex scalar field with different initial profiles and/or different properties.

\begin{figure}
    \centering
    \begin{subfigure}{0.5\textwidth}
        \includegraphics[width=\linewidth]{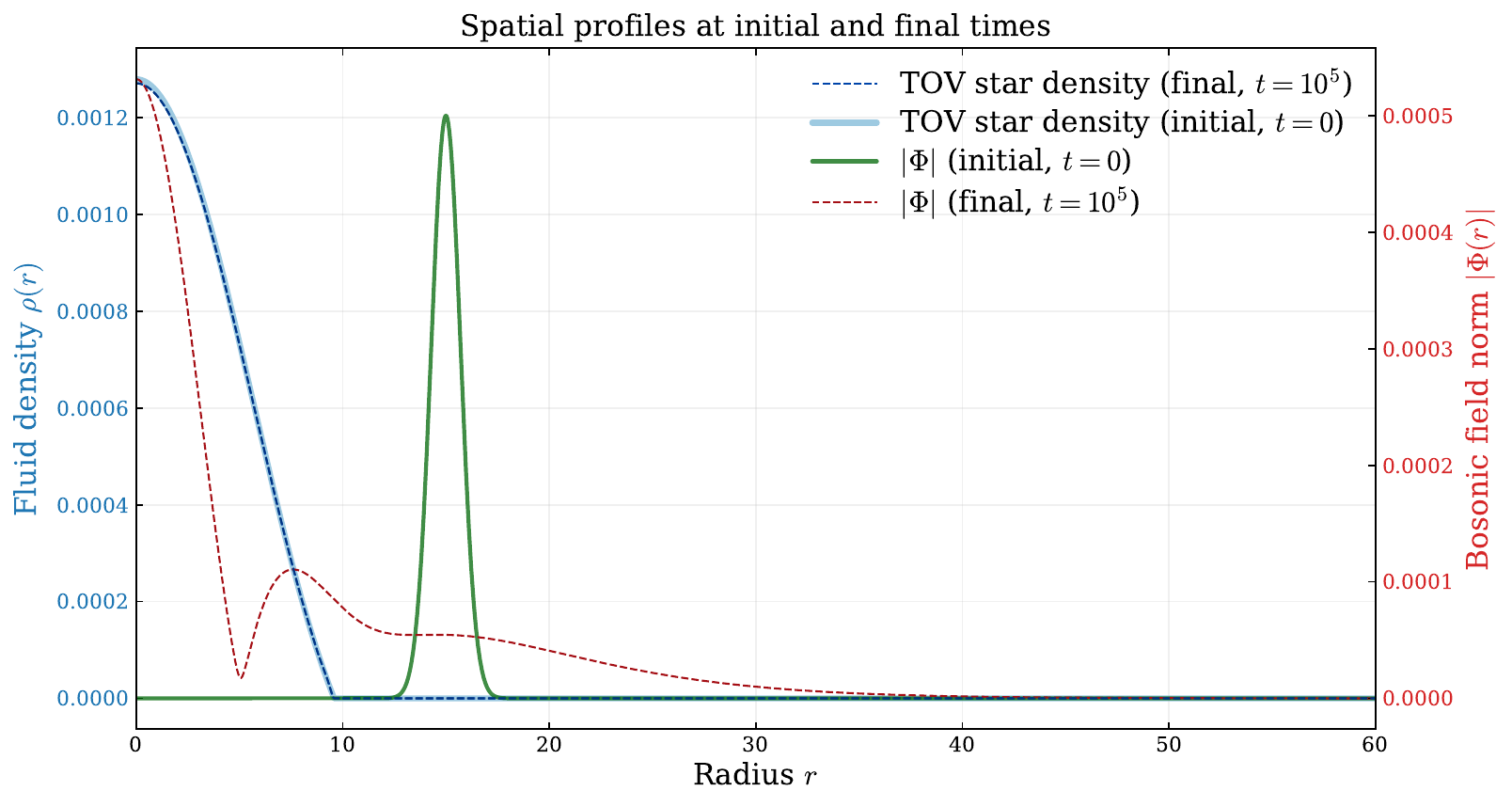}
        \caption{$m=0.7$.}
    \end{subfigure}\hfill
    \begin{subfigure}{0.5\textwidth}
        \includegraphics[width=\linewidth]{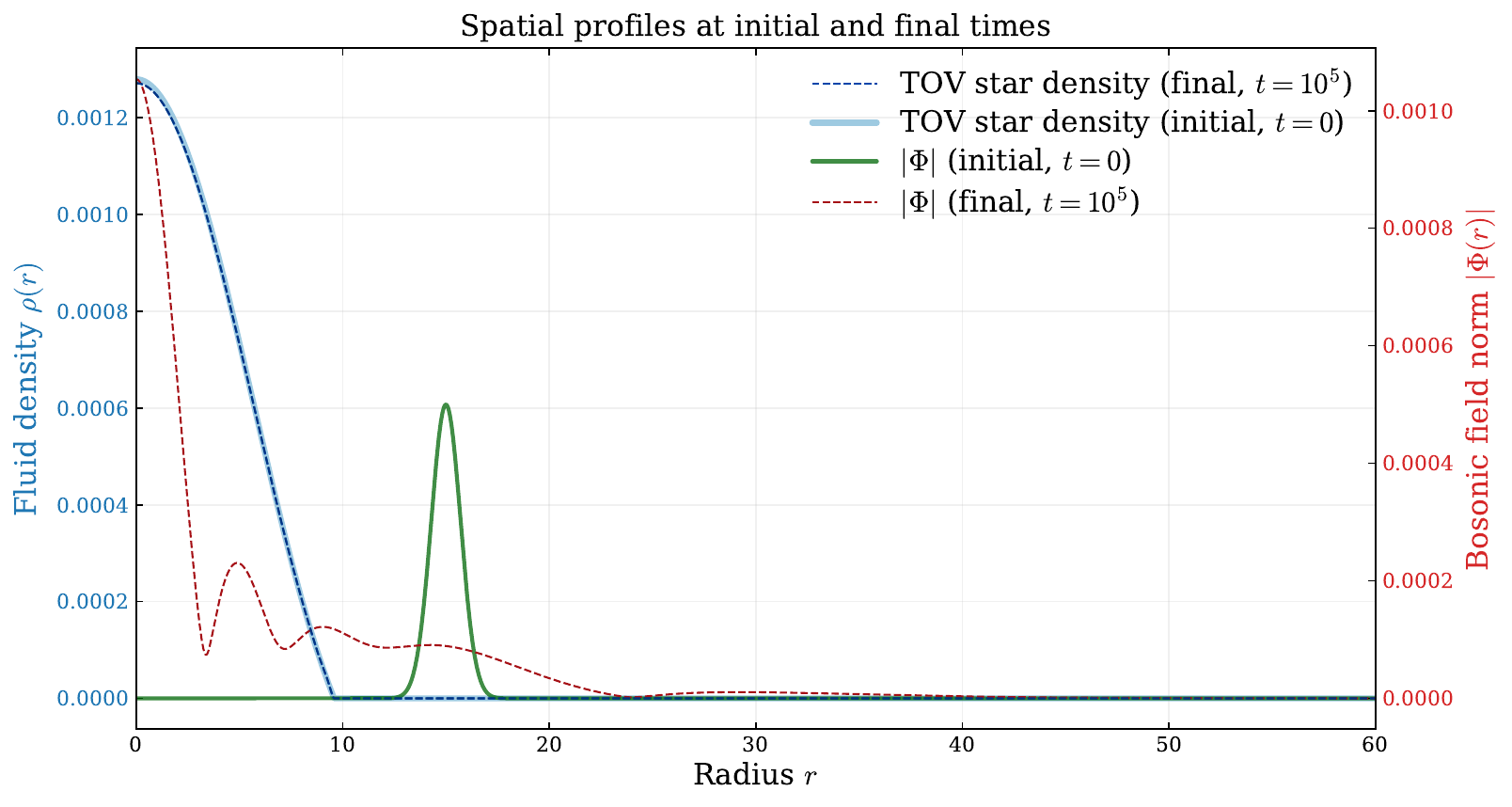}
        \caption{$m=1$.}
    \end{subfigure}\hfill
    \begin{subfigure}{0.5\textwidth}
        \includegraphics[width=\linewidth]{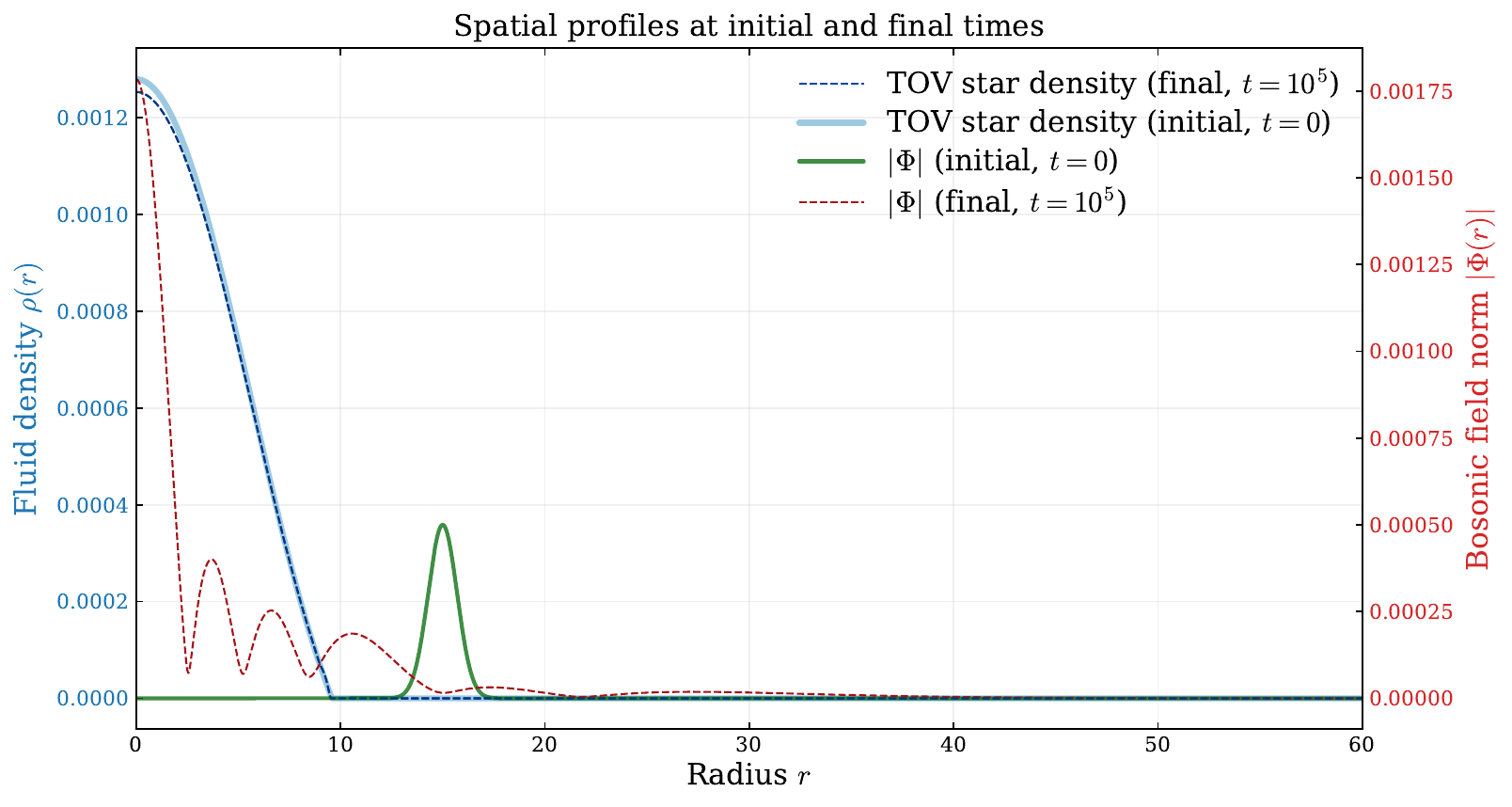}
        \caption{$m=1.3$.}
    \end{subfigure}
\caption{Initial and final profiles of the star density and complex scalar field norm, using three different values for the scalar field mass $m=(0.7,1.0,1.3)$. In all three cases the TOV star is such that $\rho_c=1.28\times 10^{-3}$, $\Gamma=2$ and $K=100$.}
\label{perfilines}
\end{figure}

First, we have performed simulations considering different values of the boson mass parameter varying from \mbox{$m=0.5$} to \mbox{$m=1.5$} (with steps of $0.1$), using the same initial profile of the scalar field with $A_\Phi=5\times 10^{-4}$, $r_0=15$, and $s_0=1$ in all cases. Figure~\ref{perfilines} shows the initial and final profiles of both the star density, and the norm of the complex scalar field, for three of those simulations with $m=(0.7,1.0,1.3)$, up to a final time $T=10^5$.

In all cases the complex field falls onto the gravitational well of the TOV star, forming distinct quasi-stationary states centered around the origin. Notice how the number of peaks in the scalar field norm, their positions, and their amplitudes are vastly dependent on the bosonic mass $m$.  Also, the density of the TOV star becomes more distorted as $m$ increases. Furthermore, even though the number of peaks in the scalar field norm and their amplitude increase, the whole scalar field distribution becomes more compact as we increase $m$. As we shall see below, this behavior holds when averaging these quantities in a late-time window (refer to section~\ref{Core_Formation}). 

\begin{figure}
    \centering
    \begin{subfigure}{0.5\textwidth}
        \includegraphics[width=\linewidth]{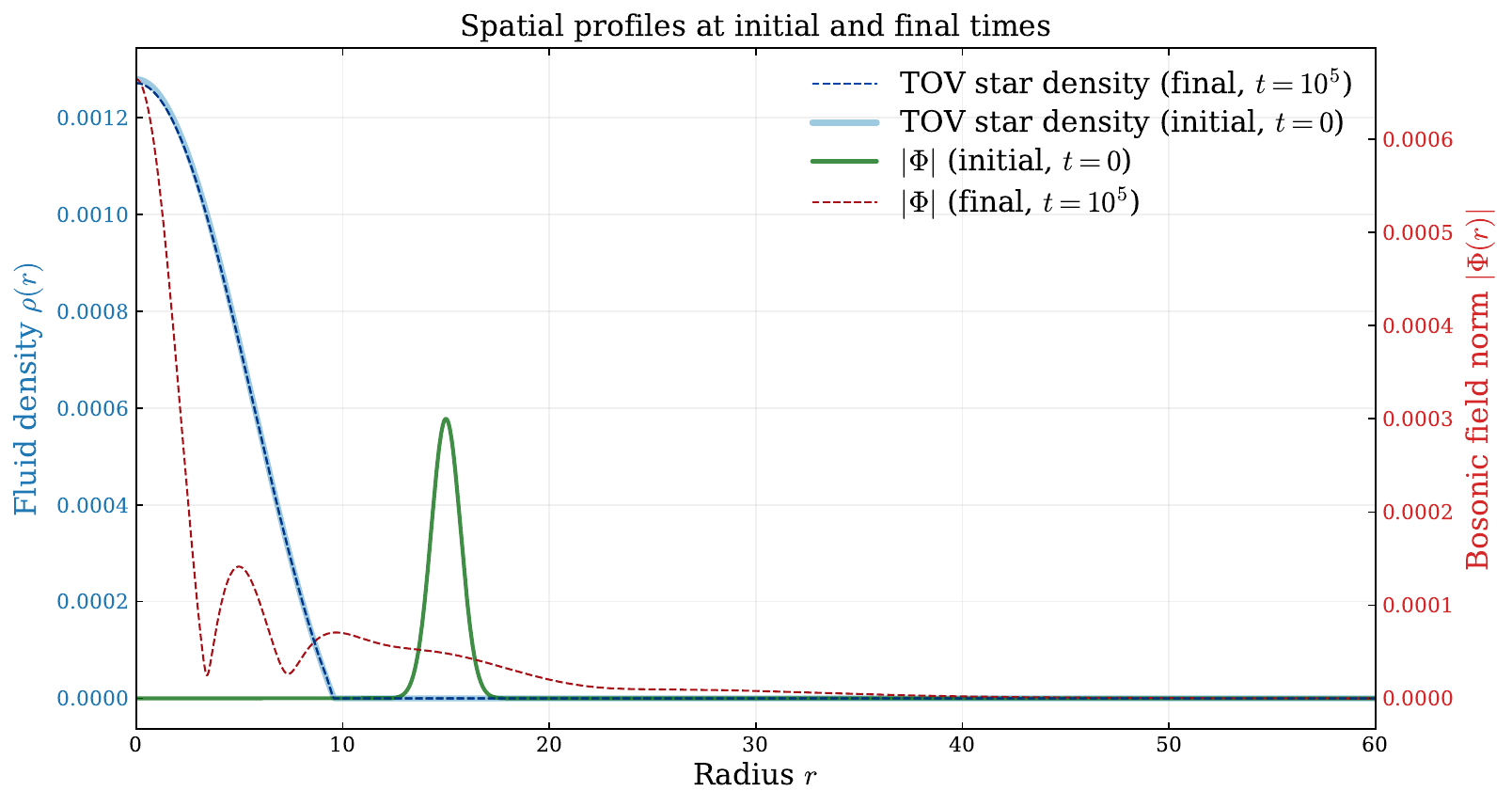}
        \caption{$A_\Phi=3\times 10^{-4}$, $r_0=15$, $s_0=1$, and $m=1$.}
    \end{subfigure}\hfill
    \begin{subfigure}{0.5\textwidth}
        \includegraphics[width=\linewidth]{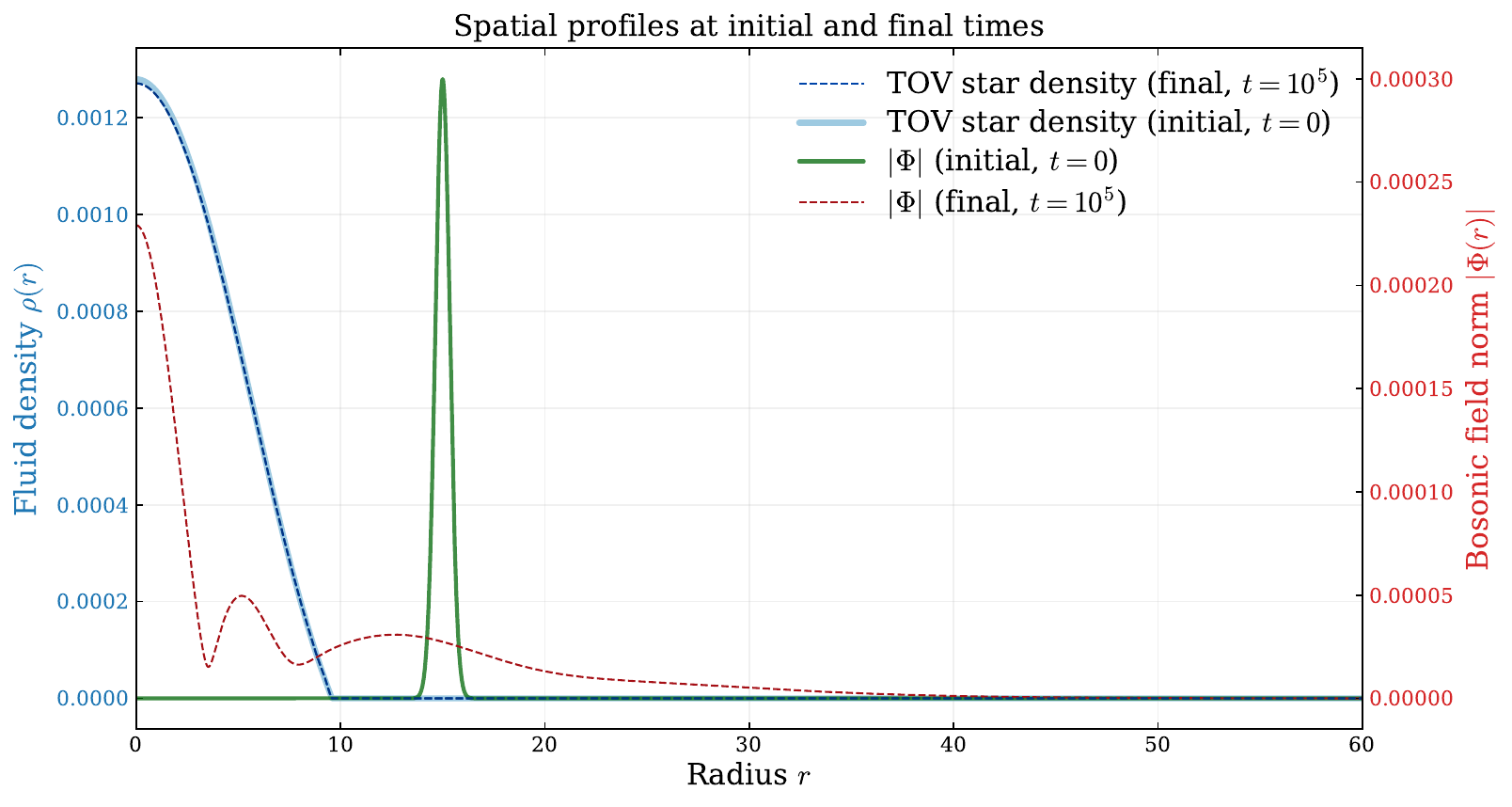}
        \caption{$A_\Phi=3\times 10^{-4}$, $r_0=15$, $s_0=0.5$, and $m=1$.}
    \end{subfigure}\hfill
    \begin{subfigure}{0.5\textwidth}
        \includegraphics[width=\linewidth]{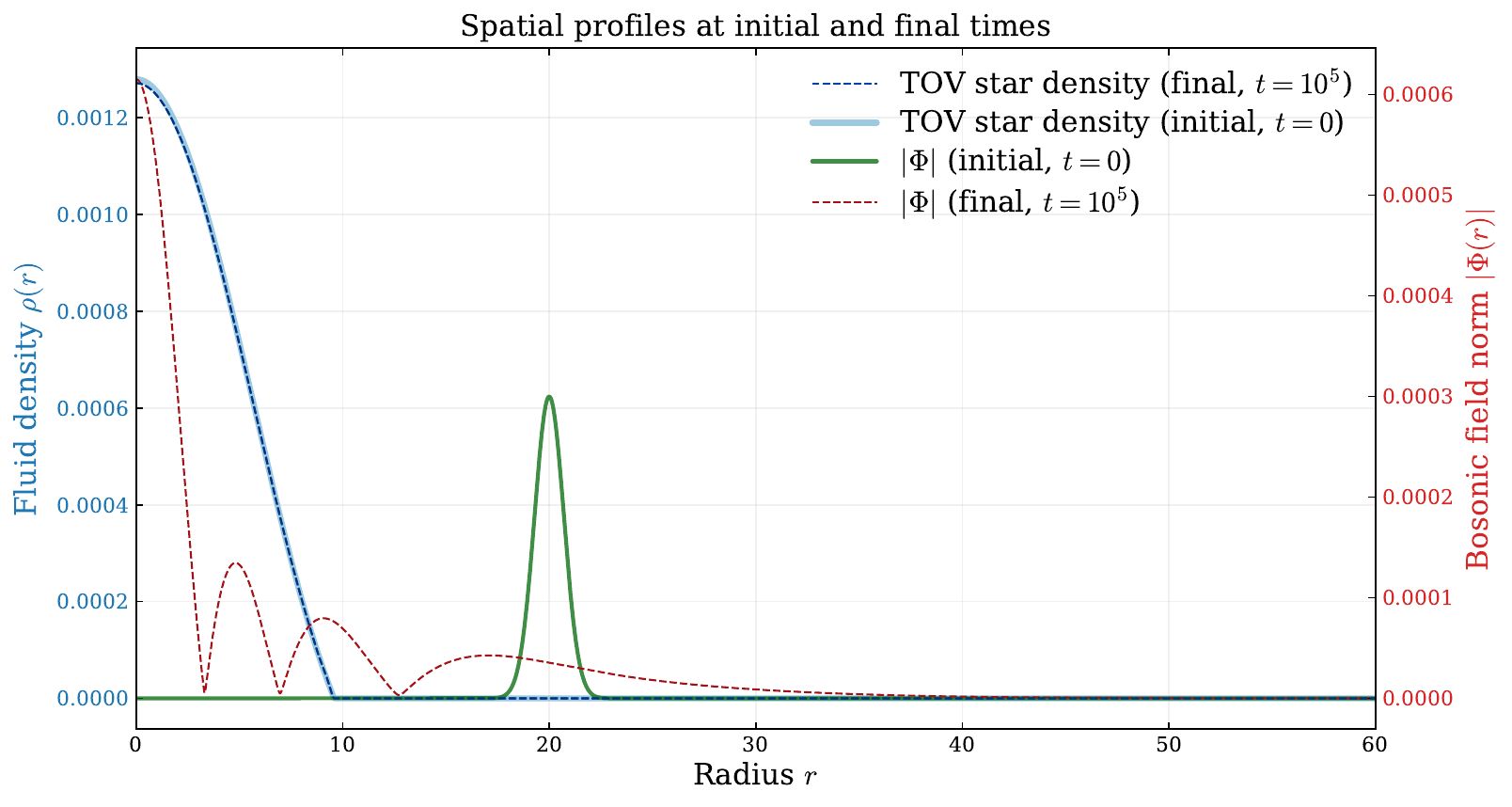}
        \caption{$A_\Phi=3\times 10^{-4}$, $r_0=20$, $s_0=1$, and $m=1$.}
    \end{subfigure}
    \caption{Initial and final profiles of the star density and the complex scalar field norm using $m=1$ and different parameters for the initial gaussian pulse. In all three cases the TOV star is such that $\rho_c=1.28\times 10^{-3}$, $\Gamma=2$ and $K=100$ for the TOV Star.}
    \label{fig:Initial_Final_Profiles_NS_CF_Geo_Var}
\end{figure}

In order to assess the impact of the shape of the initial profile of the complex scalar field on the final configuration of the system, we now keep the bosonic mass fixed at $m=1$, vary the width and center of the initial gaussian profile, and adjust its amplitude accordingly in order to prevent black hole formation. The results of these simulations are presented in figure \ref{fig:Initial_Final_Profiles_NS_CF_Geo_Var}. Notably, the position of the peaks in the quasi-stable final configuration of the complex scalar field seems to be independent of the parameters of the initial profile, and their only effect is that more smaller nodes appear when setting the center of the initial pulse further away from the origin. We will discuss this in more detail in section \ref{Geo_Influence} below.

\subsection{Complex scalar field profiles and Fourier analysis}
\label{Fourier}

\begin{figure} 
    \centering
    \includegraphics[width=\linewidth]{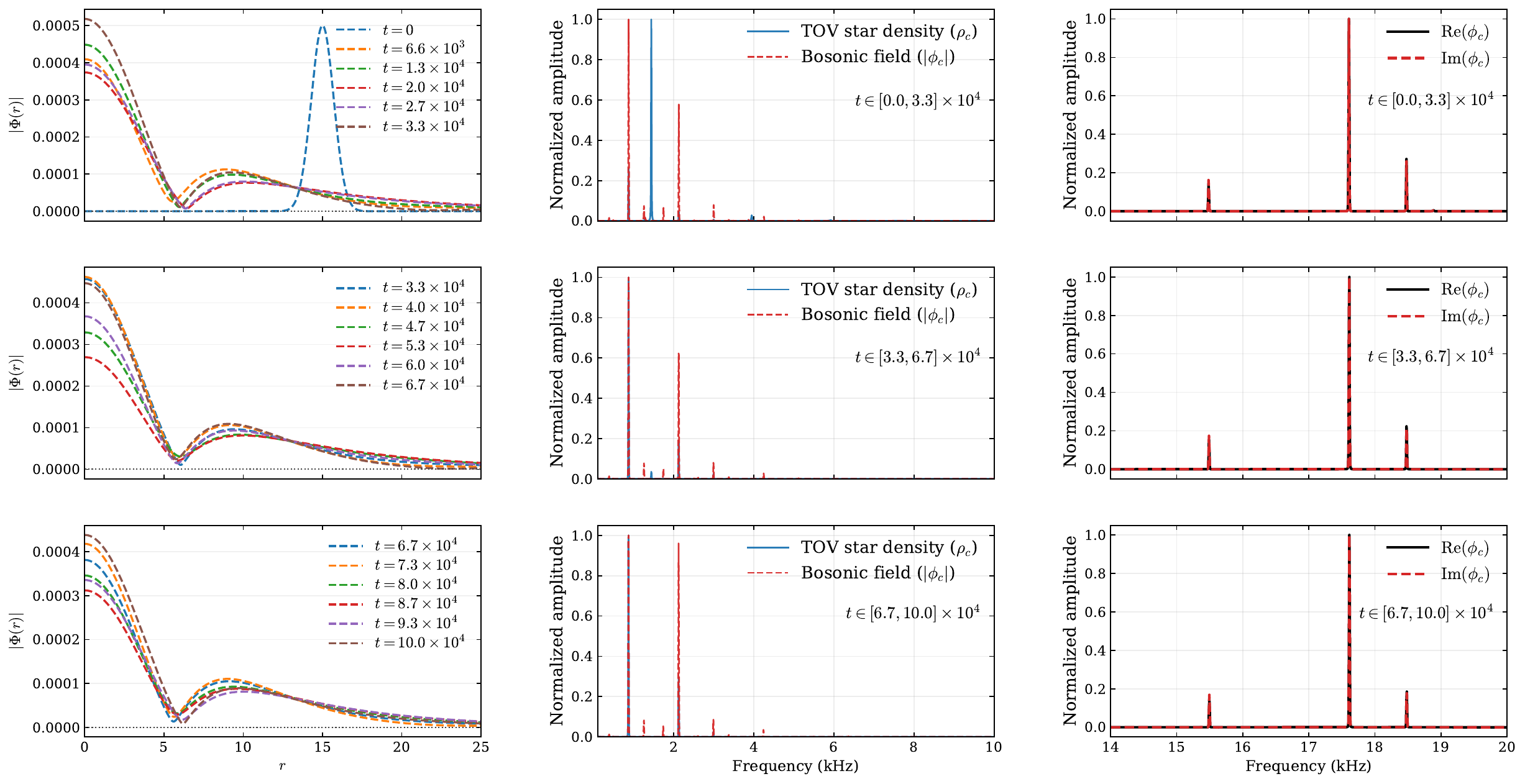}
    \caption{Complex scalar field profiles and Fourier spectra for different time windows using $m=0.6$.  Left column: Scalar field norm profiles at different times.  Center column: Fourier spectra of the central value of the scalar field norm and of the TOV star central density. Right column: and Fourier spectra of the central value of the complex field real and imaginary parts.}
    \label{fig:Fourier_m_0p6}
\end{figure}

\begin{figure} 
    \centering
    \includegraphics[width=\linewidth]{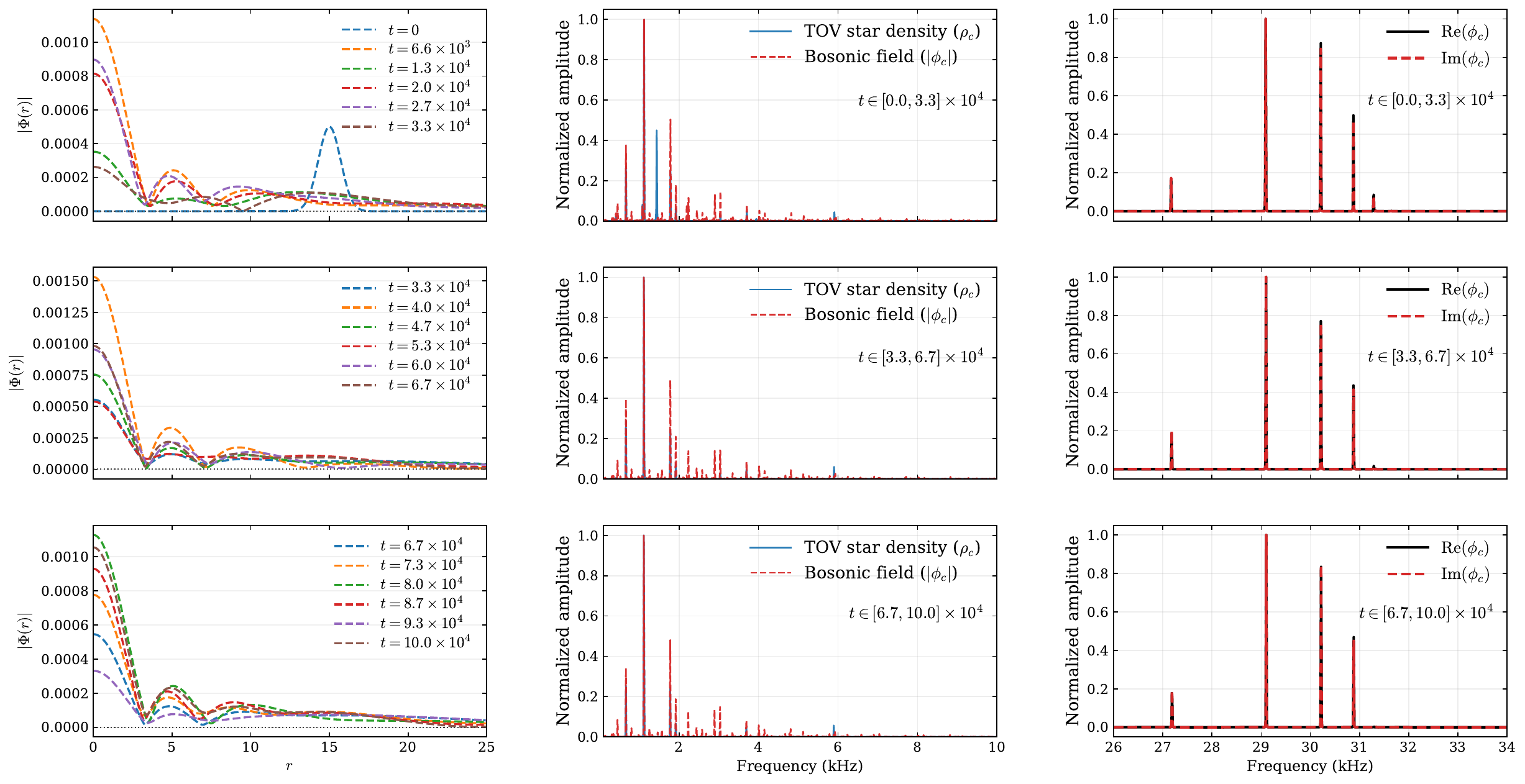}
    \caption{Complex scalar field profiles and Fourier spectra for different time windows using $m=1.0$.  Left column: Scalar field norm profiles at different times.  Center column: Fourier spectra of the central value of the scalar field norm and of the TOV star central density. Right column: and Fourier spectra of the central value of the complex field real and imaginary parts.}
    \label{fig:Fourier_m_1p0}
\end{figure}

\begin{figure} 
    \centering
    \includegraphics[width=\linewidth]{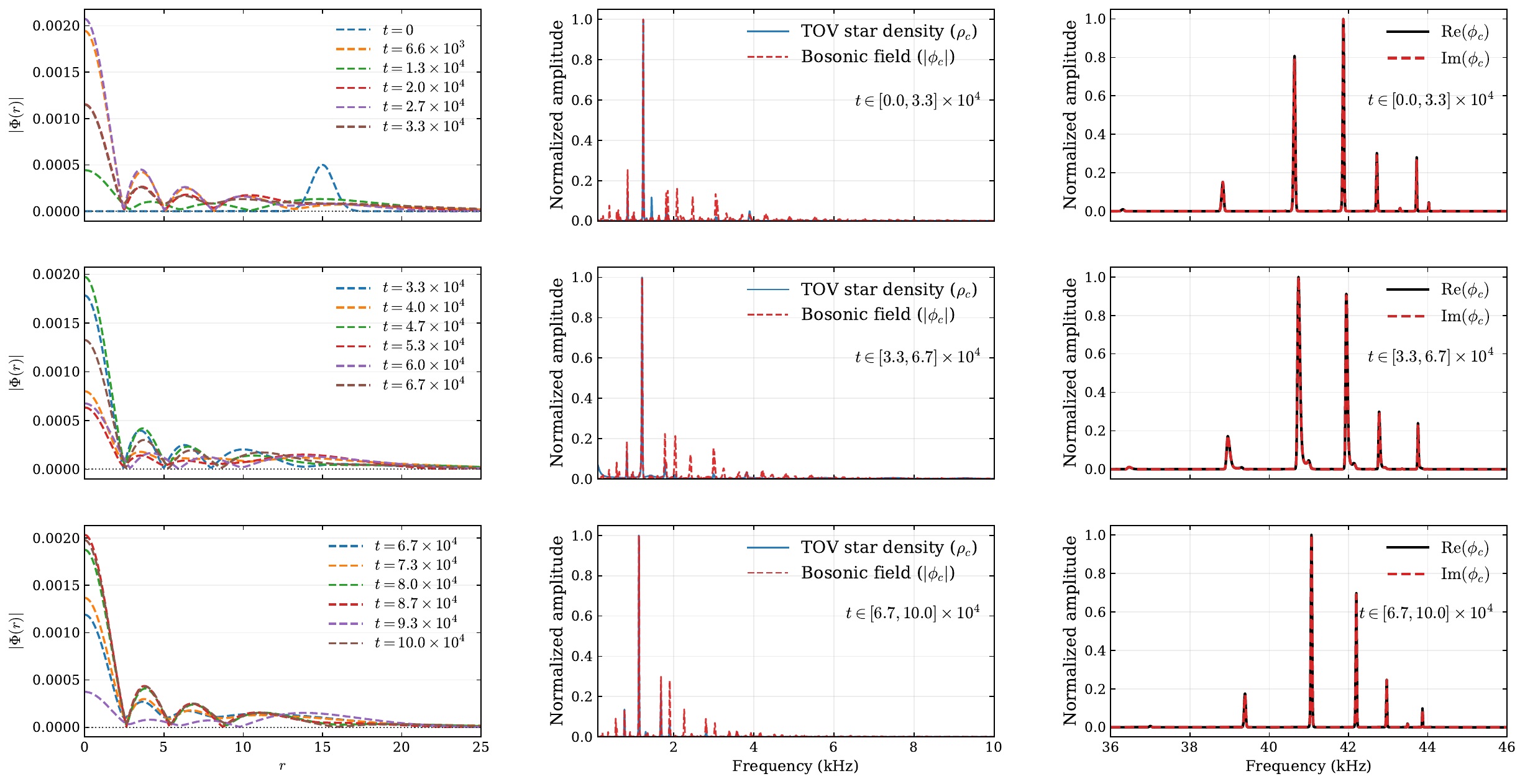}
    \caption{Complex scalar field profiles and Fourier spectra for different time windows using $m=1.4$.  Left column: Scalar field norm profiles at different times.  Center column: Fourier spectra of the central value of the scalar field norm and of the TOV star central density. Right column: and Fourier spectra of the central value of the complex field real and imaginary parts.}
    \label{fig:Fourier_m_1p4}
\end{figure}

Having observed accretion of the complex field onto the gravitational potential well of the star, we are now interested in studying the final configurations in more detail. With such an aim, in what follows we will consider the complex field profiles at different times throughout the evolution, together with a Fourier analysis in different time windows applied to the central density of the TOV star, the central amplitude of the scalar field norm, as well as the central values of the real and imaginary parts of the field. In particular, we look for an overlap between the oscillation frequencies, suggesting gravitational coupling, as was already shown in~\cite{Lazarte:2025}.  As was the case in the previous section, and for the sake of brevity, in figures~\ref{fig:Fourier_m_0p6}, \ref{fig:Fourier_m_1p0} and \ref{fig:Fourier_m_1p4} we show the results for simulations with $m\in\{0.6,1.0,1.4\}$, again fixing the initial gaussian pulse such that $A_\Phi=5\times 10^{-4}$, $r_0=15$, $s_0=1$.

As expected, the oscillation frequencies at late times for the norm of the complex scalar field and the TOV star central density are the same, as a result of gravitational coupling~\cite{Lazarte:2025} (in fact, this is also true for the oscillations in the maximum of the radial metric coefficient $A$ and the minimum of the lapse function $\alpha$, but we omit those plots for the sake of brevity). It is interesting to emphasize the fact that increasing the bosonic mass $m$ leads to the appearance of new oscillating modes for the central value of both the norm of the complex field and the TOV star central density, as expected from the analysis in~\cite{Lazarte:2025}, and moreover, that the oscillating frequencies $\Omega_n$ for such quantities correspond to the difference between two specific frequencies $\omega_i$ and $\omega_j$ of the central value of the real (or imaginary) part of the complex field, in other words $\Omega_n=\omega_i-\omega_j$, as was also shown in~\cite{Lazarte:2025}. The latter observation might be easier to verify by eye in the $m=0.6$ case (figure \ref{fig:Fourier_m_0p6}). This shows that even though our initial data profile results in a much more dynamic evolution than a simple gaussian cloud centered at the origin, once the transient evolution settles into its final state, it is essentially the same as the former, suggesting the shedding of geometric information contained in the initial data. This will be discussed in more detail in section~\ref{Geo_Influence} below.

\begin{figure} 
    \centering
    \begin{subfigure}[t]{0.55\textwidth}
        \includegraphics[width=\linewidth]{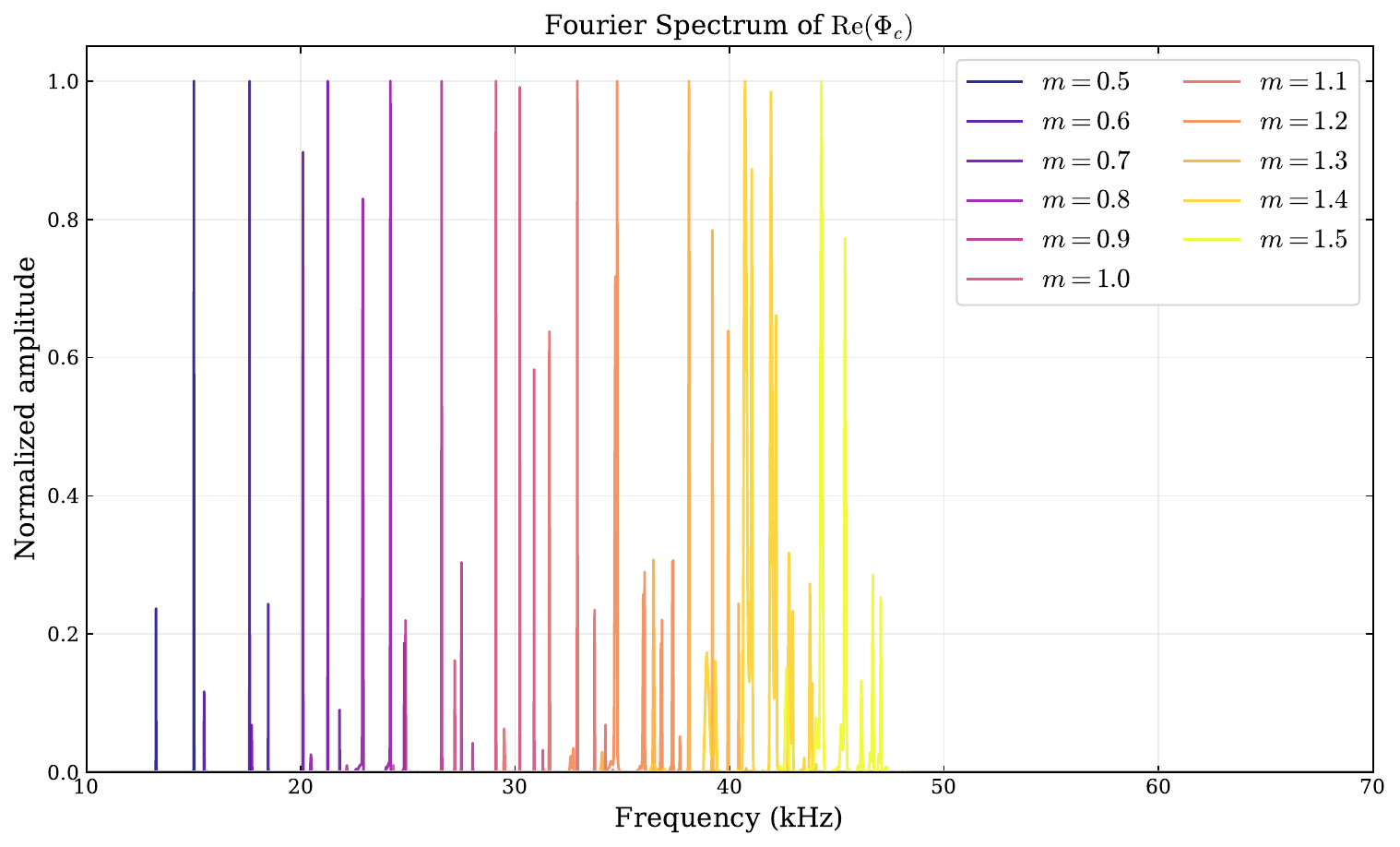}
    \end{subfigure}\hfill
    \begin{subfigure}[t]{0.45\textwidth}
        \includegraphics[width=\linewidth]{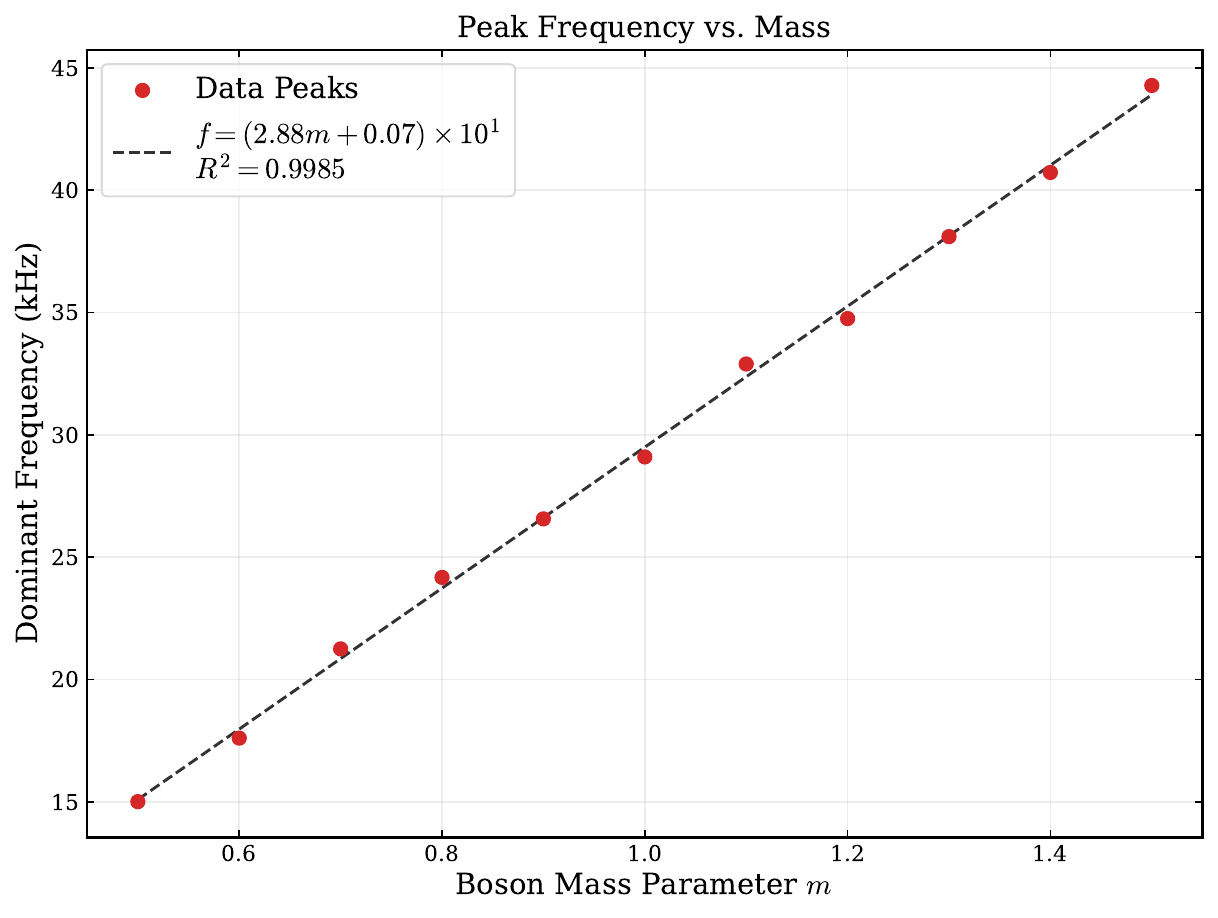}
    \end{subfigure}\hfill
\caption{Fourier spectra of the central value of the real and imaginary parts of the complex field, and its dependence on the bosonic mass $m$. Left: Fourier spectra for different values of the bosonic mass $m$.  Right: Dominant Fourier frequency as a function of mass, and linear fit to the data.}
\label{fig:Freq_vs_Mass}
\end{figure}

Additionally, the central values of the real and imaginary parts of the complex field oscillate with frequencies that shift as a function of the bosonic mass $m$. What is more, it does so proportionally, that is, increasing $m$ leads to a shift to the right in its respective Fourier spectra, and viceversa.  Additionally, we found that this shift in the frequencies as a function of $m$ is linear, with an excellent correlation coefficient of $R^2=0.9985$, as is shown in figure~\ref{fig:Freq_vs_Mass}.

In order to understand the linear scaling of the dominant Fourier frequency with the boson mass parameter $m$, let us consider again the Klein--Gordon equation:
\begin{equation}
(\Box-m^2 )\phi=0 \; ,
\end{equation}
Expanding the d'Alembertian operator as $\Box\approx-\partial_t^2+\nabla^2$ (for a flat spacetime, just as a rule of thumb), and making use of a harmonic ansatz for the late time stationary state, $\phi(t,r)=e^{i\omega t}\psi(r)$, we immediately obtain an eigenvalue problem in the Sturm--Liouville theory \cite{arfken2013mathematical} for the spatial profile: 
\begin{equation}\label{eigenequation}
\omega^2\psi+\nabla^2\psi-m^2\psi\approx0 \quad\Longleftrightarrow\quad (-\nabla^2)\psi\approx(\omega^2-m^2)\psi\; .
\end{equation}
We can, therefore, define an effective squared wave number $k_{\text{eff}}^2$ via the Rayleigh quotient, as the spatial profile approximately satisfies an eigenvalue equation for the self-adjoint operator $\nabla^2$ \cite{arfken2013mathematical}, in order to be able to get an algebraic bound for the term $-\nabla^2\psi$ (and get $-\nabla^2\psi\approx k_{\text{eff}}^2 \psi$, where the equality would be precise if $\psi$ were to be an eigenfunction of the differential operator, which is the case in the flat-space limit). In particular, this can be done as:
\begin{align*}
k_{\mathrm{eff}}^2
&\equiv
\frac{\displaystyle\int d^3x \psi^*(-\nabla^2)\psi}
{\displaystyle\int d^3x |\psi|^2} =
\frac{\displaystyle-\int d^3x \psi^*\nabla^2\psi}
{\displaystyle\int d^3x |\psi|^2} =
\frac{\displaystyle\int d^3x \left[(\nabla\psi^*)\cdot(\nabla\psi)
-\nabla\cdot(\psi^*\nabla\psi)\right]}
{\displaystyle\int d^3x |\psi|^2} \\&=
\frac{\displaystyle\int d^3x |\nabla\psi|^2
-\oint_{\partial V}\psi^*\nabla\psi\cdot d\mathbf S}
{\displaystyle\int d^3x |\psi|^2} =
\frac{\displaystyle\int d^3x |\nabla\psi|^2}
{\displaystyle\int d^3x |\psi|^2}
\ge 0\; ,
\end{align*}
where the last equality follows after reasonably assuming asymptotic decay at spatial infinity (notice that the definition of $k_\text{eff}^2$ is literally the definition of the expected value for the squared momentum, given $\hbar=1$). The reason this particular quotient is defined as this is that, given a differential operator $\mathcal{L}$, the value $\lambda=\frac{\int f^*\mathcal{L}fdV}{|f|^2}$ minimizes the error $\int |\mathcal{L}f-\lambda \phi|^2dV$ in the $L^2$ function space. Consequently, the dispersion relation in eq. \ref{eigenequation} becomes:
\begin{equation}
\omega^2\approx m^2+k_{\mathrm{eff}}^2\; .
\end{equation}

If the concentrated bosonic core has a characteristic radius $R$, standard uncertainty scaling for momentum now implies \cite{delapena2014mecanica}: 
\begin{equation}
k_{\mathrm{eff}}\sim \frac{1}{R} \; .
\end{equation}

In our numerical simulations, the first peak in the late-time quasi-stationary profiles ranges from $R \sim 4$ to $12$ in geometrized units (refer to Figure~\ref{radiusvsmass}), which makes $k_{\text{eff}}^2$ range between $6\times10^{-3}$ and $6\times10^{-2}$. Given that the bosonic mass parameter varies within $m\in[0.5, 1.5]$, making $m^2\in[0.25, 2.25]$, it follows directly that $k_{\mathrm{eff}}^2/m^2 \ll 1$ holds across the parameter space. Therefore:
\begin{equation}
\omega \approx  m\sqrt{1+\frac{k_{\mathrm{eff}}^2}{m^2}} \approx m \left( 1+\frac{k_{\mathrm{eff}}^2}{2m^2}\right) \approx m \; .
\end{equation} 
Making the expected dependence between the leading frequency of the transform $f$ and the mass $m$ in $\text{kHz}$ be: 
\begin{equation}
f = \frac{1}{4.926\times 10^{-6}s} \left( \frac{\omega}{2\pi} \right) 
\approx \frac{1}{4.926\times 10^{-6}\text{s}} \left( \frac{m}{2\pi} \right) \approx (32.3~\text{kHz}) \: m \; .
\end{equation} 
Thus not only proving linearity with mass, but also showing that its slope approaches the non-stationary and highly dynamic value found in the simulations, $28.8~\text{kHz}$. The fact that the numerical slope is smaller than the theoretical value is to be expected: due to gravitational time dilation, the frequencies as measured in coordinate time are smaller than those measured in proper time, as was done in our simple flat-space estimation.

\begin{figure} 
    \centering
    \includegraphics[width=\linewidth]{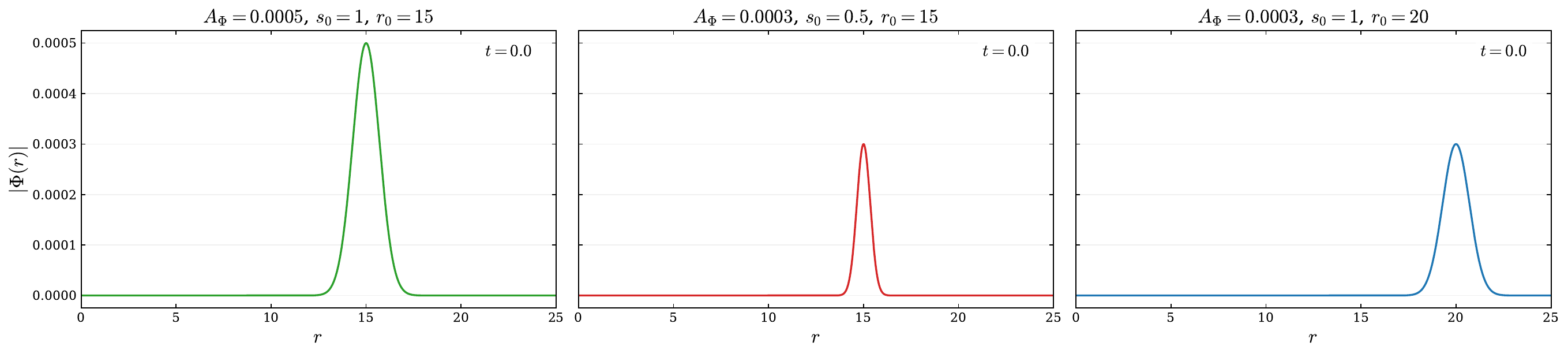}
    \caption{Initial profiles for the complex scalar field for the three configurations under study.}
    \label{fig:initial_profiles_geometry}
\end{figure}

\begin{figure} 
    \centering
    \includegraphics[width=\linewidth]{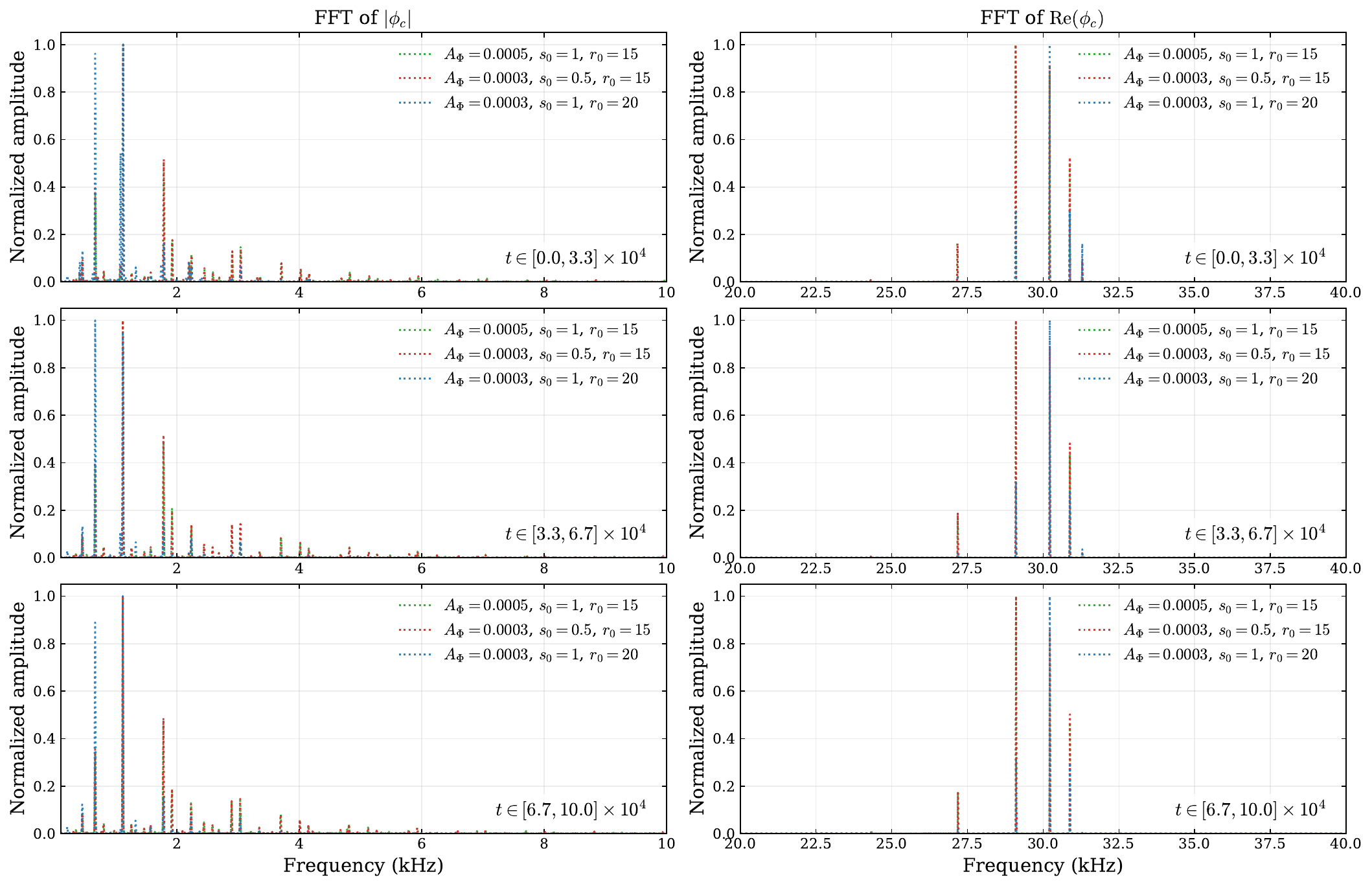}
    \caption{Persistent Fourier frequencies for the central values of the complex scalar field norm (left), and the real part of the scalar field (right). Due to gravitational coupling, the persistence of the frequencies also applies to the central density of the TOV star and the imaginary part of the complex field.}
    \label{fig:Overlapped_Fourier_Geometry}
\end{figure}

Initially, one may think that the frequencies should be dependent on the initial geometric properties of the bosonic field, but small changes in them turn out to keep the general phenomenology invariant, maintaining peak positions constant and changing only the amplitude of each peak in the Fourier spectra. In order to offer proof of this independence, we present three simulations with $m=1.0$ in Figure~\ref{fig:Overlapped_Fourier_Geometry}: One with $A_\Phi=5\times 10^{-4}$, $r_0=15$ and $s_0=1.0$, a second one with $s_0=1.0$ again but with $r_0=20$ and $A_\Phi=3\times 10^{-4}$, and a third one changing $s_0$ to $s_0=0.5$ and with $A_\Phi=3\times 10^{-4}$ and $r_0=15$ (Figure~\ref{fig:initial_profiles_geometry} shows the initial configuration for these three cases). Once again, the late-time behavior seems oblivious to the initial configuration of the scalar field.

\subsection{Bosonic core formation}
\label{Core_Formation}

Having shown the appearance of gravitational coupling, the immediate interesting question to consider is whether a long-lived stationary configuration for the bosonic complex scalar field and the TOV star is possible given enough time of evolution. Taking an off-centered gaussian profile as initial data for the complex scalar field results in a highly dynamic configuration for the system, as the $\phi(r,t)$ profiles shown in the previous sections suggest, particularly as the bosonic mass increases. In that sense, evolving for $10^5$ time units seemed to be insufficient in order to reach a stationary final profile for the complex field or the TOV star density. However, it is also important to notice that, as suggested by the plots in Figure~\ref{perfilines}, the number of peaks in the final profile of the complex field increases as $m$ increases, but they also become more concentrated around the origin, thus suggesting the possibility of forming a bosonic core if evolved for a much longer time.

\begin{figure} 
\centering
\includegraphics[width=\linewidth]{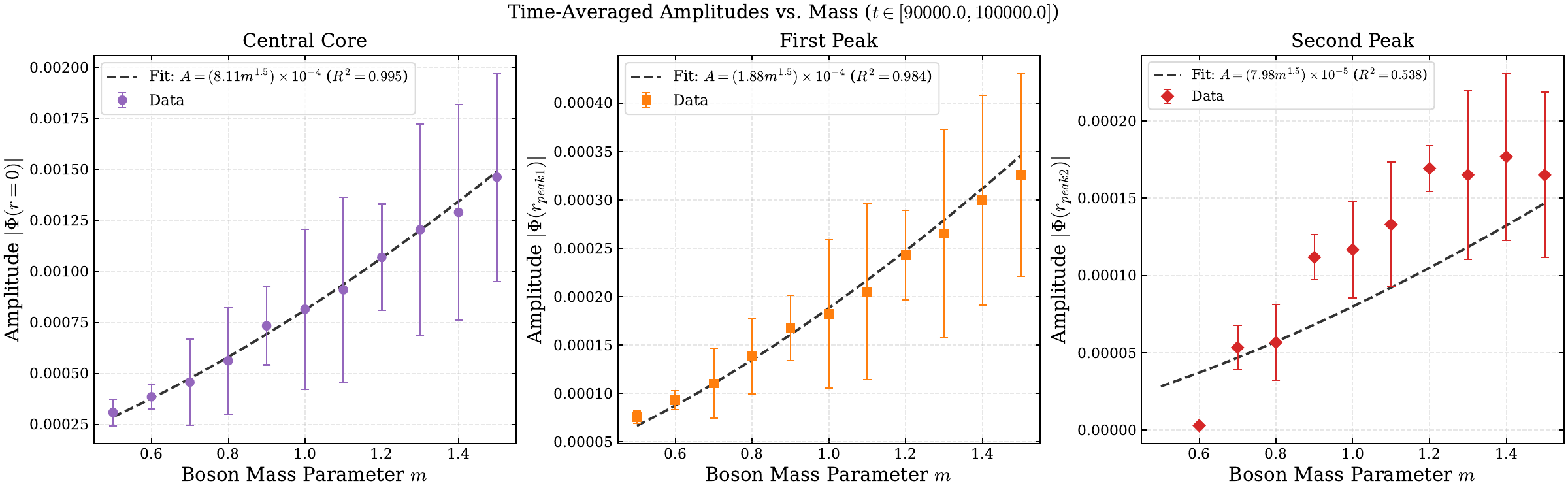}
\caption{Average of the complex scalar field norms at $r=0$ and at the first two peaks, and fit to a curve proportional to $m^{3/2}$. The uncertainty in each point is represented by the standard deviation of the amplitudes in the selected time window. Notice the excellent $R^2$ value in the first two plots. Whenever a second peak is not found the corresponding point is omitted in the plot (as was the case with $m=0.5$).}
\label{fig:Amplitudes_vs_mass}
\end{figure}

\begin{figure} 
\centering
\includegraphics[width=0.9\linewidth]{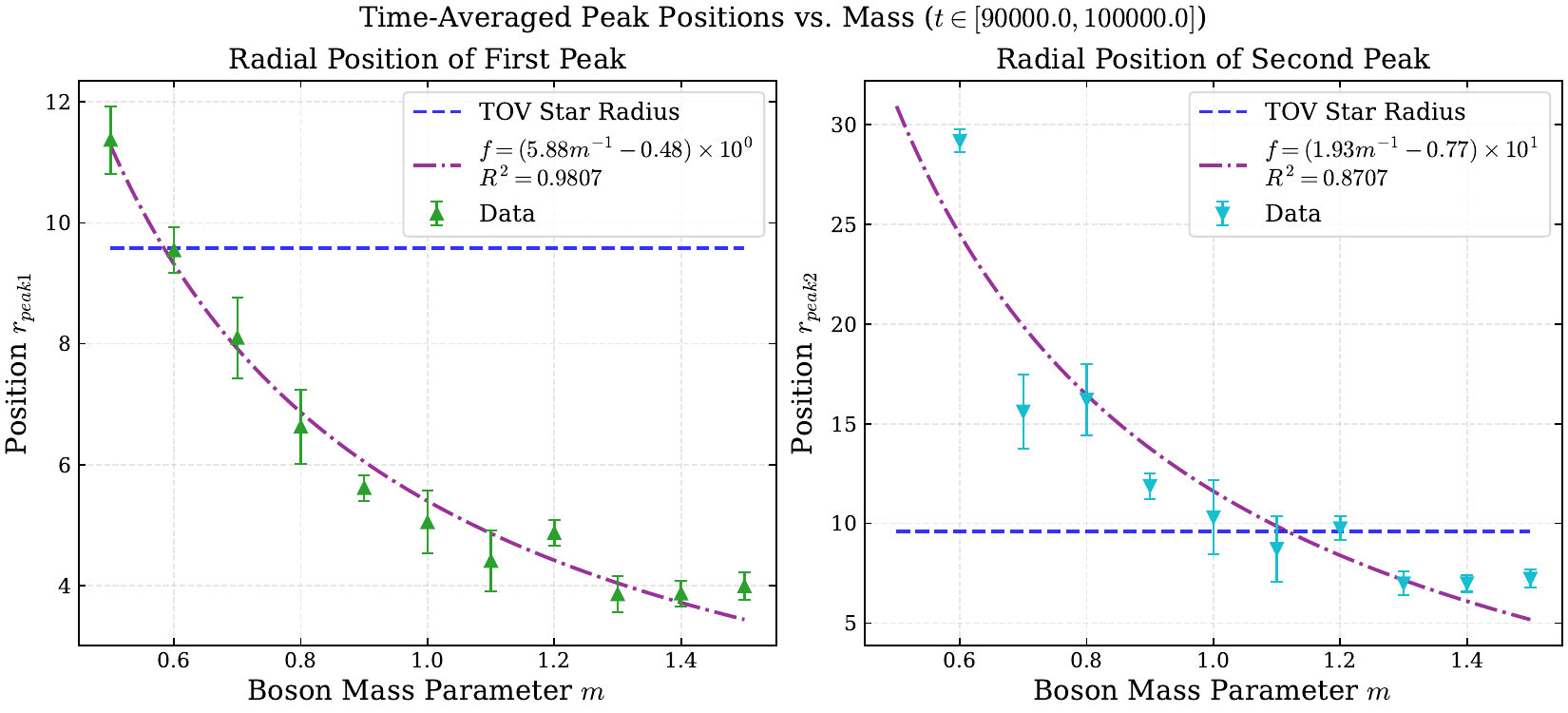}
\caption{Positions of the first two peaks of the late-time scalar field configurations as functions of $m$, and a fit to a curve proportional to $1/m$. The uncertainty in each point is represented by the standard deviation of the positions in the selected time window. Notice the excellent $R^2$ value on the left plot. Whenever a second peak is not found the corresponding point is omitted in the plot (as was the case with $m=0.5$).}
\label{radiusvsmass}
\end{figure}

In order to show this more quantitatively, we have performed a raw average of the norm of the complex scalar field for the last $10^4$ time units, both at $r=0$ as well as at the positions of the first and second peaks, for each value of the mass parameter $m$, and fitted a curve proportional to $m^{3/2}$ (this specific choice shall be addressed below). These results are as shown in Figure~\ref{fig:Amplitudes_vs_mass}. Additionally, to show that the late-time configurations become more compact as the bosonic mass $m$ is increased, we have tracked the position of the first two peaks of the spatial profile for each value of $m$, and averaged them in the same time window, as shown in Figure~\ref{radiusvsmass}.

As can be seen in these plots, not only do the peaks in the scalar field become more concentrated inside the TOV star as the bosonic mass $m$ increases, but also the amplitude of the field increases. The fact that the peaks concentrate inside the star in a way that is proportional to $1/m$ is to be expected: since our complex scalar field is not self-interacting, the reduced Compton wavelength is inversely proportional to the mass parameter~\cite{Liebling_2023}. Also, as a result of the bosons becoming more massive, they get a correspondingly smaller Compton wavelength, leading to the emergence of more peaks in the radial profiles.

As for the values of the complex field at the peaks throughout the evolution, notice that for both the central and first peaks, the value of the field at those points increases with $m$, and it does so proportionally to $m^{3/2}$. This can be verified by observing that the dynamics of the complex scalar field should conserve the total boson number (taking into account our radiative boundary conditions):
\begin{equation}
N = \int \alpha j^0 \sqrt{\gamma} \: d^3 x
= \int i \left( \bar{\phi} \partial_t \phi - \phi \partial_t \bar{\phi} \right) \alpha \sqrt{\gamma} \: d^3 x \; ,
\end{equation}
with $\sqrt{-g} = \alpha \sqrt{\gamma}$, and where $\gamma=\psi^{12}AB^2r^4\sin^2\theta$ is the determinant of the spatial metric. For our harmonic ansatz we have $\phi \propto e^{i\omega t}$, and as argued before $\omega \approx m$, so the density simplifies to $j^0 \approx 2m |\phi|^2$, making $N$ scale linearly with the boson mass. We can therefore approximate this conserved boson number by integrating the charge density over the characteristic volume of the core $V_{\text{core}}$:
\begin{equation}
N_{\text{core}} \approx \int_{\text{core}} 2m \alpha |\phi_{\text{core}}|^2 \sqrt{\gamma} \: d^3x
\sim 2m \alpha_c |\phi_{\text{peak}}|^2 V_{\text{core}} \; .
\end{equation}
With $\alpha_c$ the cental lapse. Because the physical extent of the core scales as $R \propto 1/m$, as expected and shown by our simulations, the three-dimensional core volume scales as $V_{\text{core}} \propto R^3 \propto 1/m^3$. Substituting (and noting the central lapse $\alpha_c$ is just a constant) we find:
\begin{equation}
N_{\text{core}} \propto m \left| \phi_{\text{peak}} \right|^2
\left( \frac{1}{m^3} \right) =\left| \phi_{\text{peak}} \right|^2\left( \frac{1}{m^2} \right) \; .
\end{equation}
This now implies, as the boson number is also inherently proportional to $m$:
\begin{equation}
|\phi_{\text{peak}}|^2 \propto m^3 \quad \implies \quad
|\phi_{\text{peak}}| \propto m^{3/2} \; ,
\end{equation}
justifying our choice of the fitting theoretical behavior for the main peaks. The amplitude behavior of the second peak is highly variable, and as such it is not possible to prove the $m^{3/2}$ proportionality there. This is expected, as the profiles at $T=10^5$ are still quite variable and, as such, peaks from the second onward are not expected to form any trend. In fact, small deviations from the expected trend, as well as larger standard deviations, start appearing for large masses even in the first peak amplitude plot (second panel of Figure~\ref{fig:Amplitudes_vs_mass}).

The increasing value of the complex field amplitudes, in addition to their compactness, do suggest the formation of stationary bosonic cores, even though the simulation time in this paper, $10^5$ time units corresponding to $\sim 0.4925$ seconds, proved not to be long enough to reach such a stationary state.


\subsection{Effect of the initial profile of the complex scalar field on core formation}
\label{Geo_Influence}

Initial expectations might suggest that the initial configuration of the field is deeply intertwined with its final state. Nevertheless, the final properties of the core seem to be independent of these initial parameters. In order to verify this claim, we have performed slight parameter space sweeps by varying one initial profile parameter at a time while keeping the others fixed (always using $m=1$): $A_\Phi\in\{1,2,3,4,5\}\times 10^{-4}$, keeping $s_0=1$ and $r_0=15$; $s_0\in\{0.5,0.6,0.7,0.8,0.9,1.0\}$ keeping $A_\Phi=3\times 10^{-4}$ and $r_0=15$; and $r_0\in\{15,16,17,18,19,20\}$ keeping $A_\Phi=3\times 10^{-4}$ and $s_0=1.0$. The decision to keep $A_\Phi$ tuned down to $3\times 10^{-4}$ in the last two cases comes from the fact that making $s_0$ smaller and increasing $r_0$ result in far more dynamic evolutions. 

\begin{figure} 
    \centering
    \includegraphics[width=\linewidth]{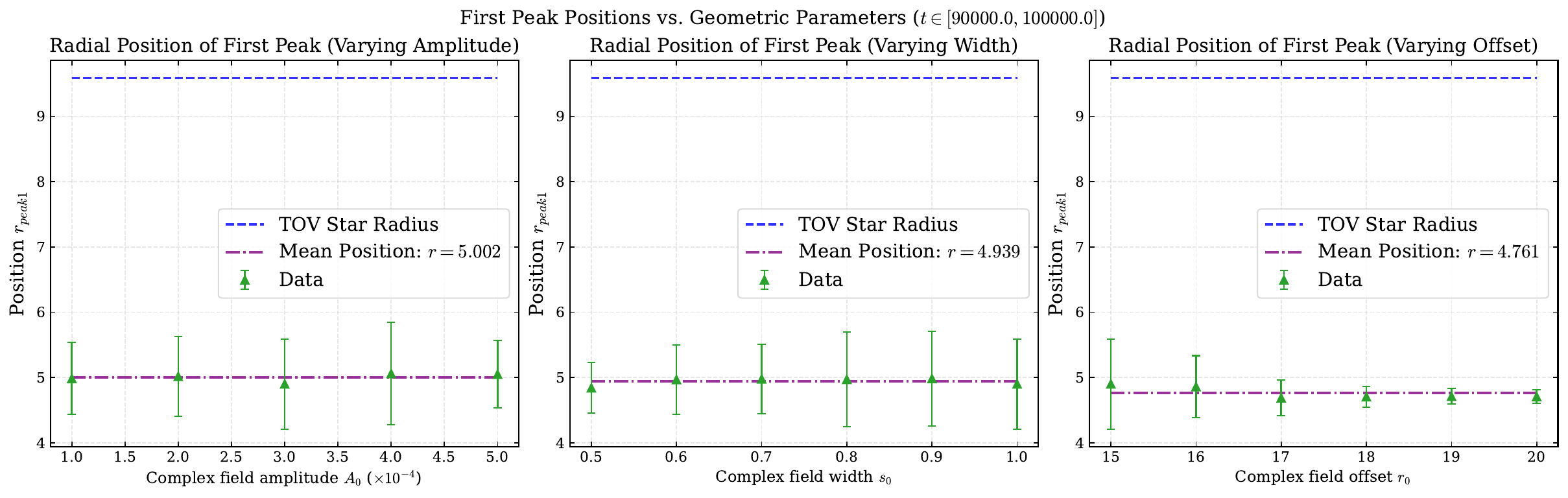}
    \caption{First Peak position as a function of the initial data parameters. Unless specified in the figure, we used $A_\Phi=3\times 10^{-4}$, $s_0=1$ and $r_0=15$.}
    \label{fig:Constant_First_Peak}
\end{figure}

\begin{figure} 
    \centering
    \includegraphics[width=\linewidth]{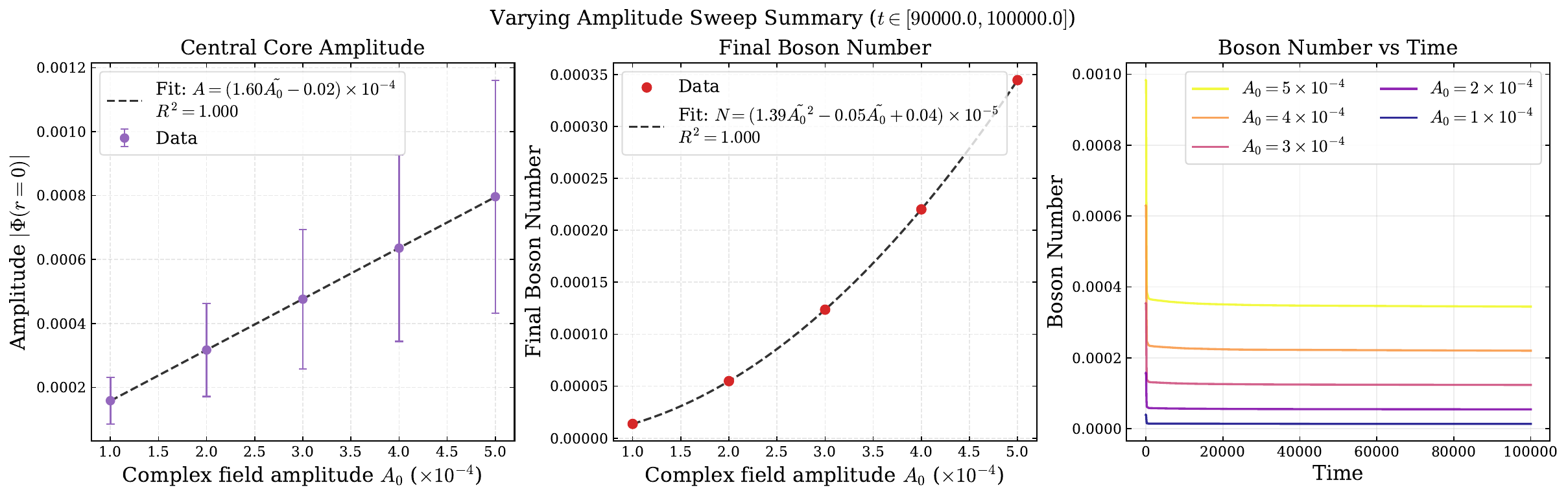}
    \caption{Averaged central norm of the complex field at late times (left), final total boson number $N$ (center), and total boson number as a function of time for different initial amplitudes $A_\Phi$. In this case we fixed $s_0=1$ and $r_0=15$.}
    \label{fig:Amplitude_Sweep_Summary}
\end{figure}

\begin{figure} 
    \centering
    \includegraphics[width=\linewidth]{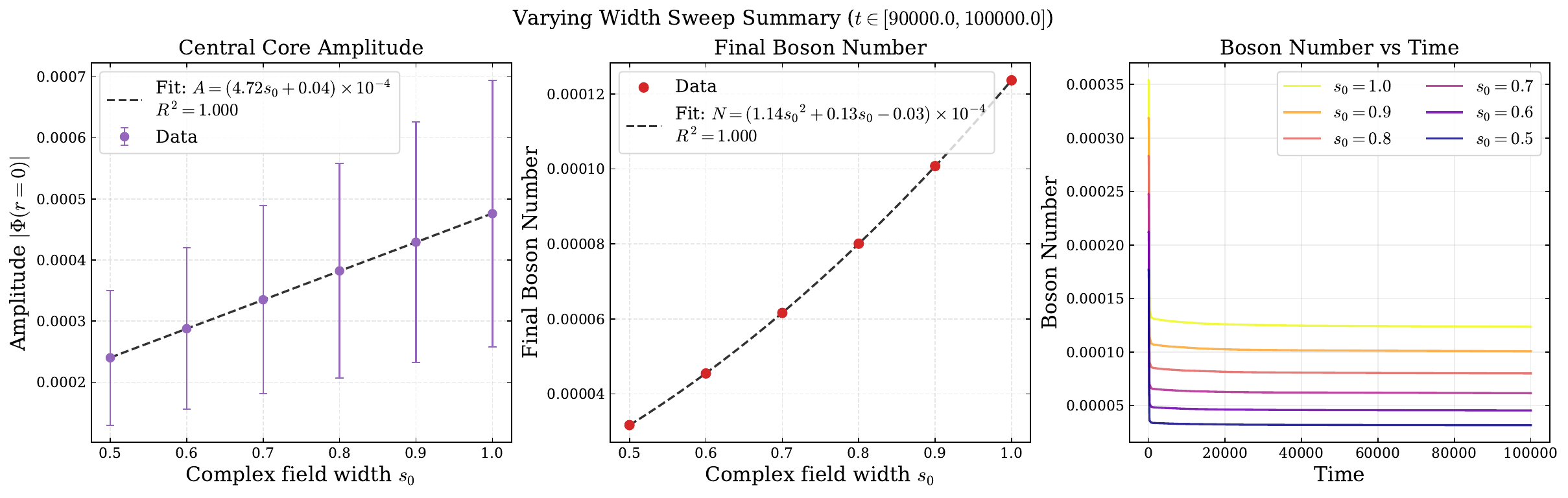}
    \caption{Averaged central norm of the complex field at late times (left), final total boson number $N$ (center), and total boson number as a function of time for different initial widths $s_0$. In this case we fixed $A_\Phi=3\times10^{-4}$ and $r_0=15$.}
    \label{fig:Width_Sweep_Summary}
\end{figure}

The positions of the first scalar field peak once we reach a quasi-stationary configuration, for the different initial data profiles, are shown in~\ref{fig:Constant_First_Peak}. As one can see, regardless of the initial conditions the first peak consistently sits around $r\sim 5$, well within the TOV star, showing that the core formation seems to be independent of the initial data parameters. The amplitude of the central core at the end of the evolution, however, does change. This is to be expected, as increasing $s_0$, $r_0$ or $A_\Phi$ corresponds to a more voluminous initial scalar field shell. The averaged central norm of the scalar field at late times, when varying $A_\Phi$ and $s_0$, as well as the final total boson number, are shown in figures \ref{fig:Amplitude_Sweep_Summary} and \ref{fig:Width_Sweep_Summary} respectively, where a linear trend was fitted for the central norm plot and a quadratic trend for the total boson number. The right panel of each figure also shows a plot of the total boson number as a function of time.  Notice that we expect the initial boson number to drop since our initial data is such that half the pulse in fact moves outward (this is a consequence of choosing momentarily static initial data).  Our radiative outer boundary conditions then allow for the outward propagating scalar field to leave our computational domain freely. But the total number of bosons rapidly settles on a constant value as the central core is trapped in the gravitational well.

The fact that the averaged central norm of the complex field scales linearly with both $A_\Phi$ and $s_0$ is to be expected.  Assuming that the final amplitude $\Phi_f$ can be expressed as a linear functional of the initial data $\phi_0$ via a spatial response function $G(r)$, we will have:
\begin{equation}
\label{scale}
\Phi_f = A \int_0^\infty G(r) \exp \!
\left[ -\frac{(r-r_0)^2}{2s_0^2}\right] dr = A s_0 \int_{-r_0/s_0}^{\infty} G(r_0+s_0 x)e^{-x^2/2} dx \; ,
\end{equation}
where we took $r\to r_0+s_0 x$ in the last equality. Formally, the fact that the functional can be written as an integral multiplied by a fixed function is a direct result of the Riesz representation theorem \cite{brenner2007mathematical}, given that $\Phi_f:L^2\to \mathbb{R}$ must be a bounded and continuous linear functional of the initial scalar field profile in the $L^2$ function space. Additionally, given that the shell is initially localized far from the origin in all our parameter swaps (in other words, $r_0 \gg s_0$), we may extend the lower integration limit to $-\infty$ with negligible error.  Furthermore, because $G(r)$ encodes the macroscopic curvature and effective potential, it varies smoothly over the width of the shell. We can therefore Taylor expand $G$ around the peak $r_0$:
\begin{equation}
G(r_0+s_0 x) = G_0 + s_0 x G_1 + \frac{s_0^2x^2}{2}G_2 + \mathcal{O}(s_0^3), \qquad G_n := G^{(n)}(r_0)\; .
\end{equation}
Equation~\ref{scale} then reduces to:
\begin{align}
\Phi_f &\approx As_0 \Bigg[ G_0 \int_{-\infty}^{\infty}e^{-x^2/2}dx + s_0 G_1 \int_{-\infty}^{\infty}x e^{-x^2/2}dx \nonumber + \frac{s_0^2G_2}{2} \int_{-\infty}^{\infty}x^2e^{-x^2/2}dx + \cdots \Bigg] \; .
\end{align}

Evidently, the integrals with an odd power for $x$ vanish, while the remaining terms are proportional to $s_0^n$ with $n \geq 3$, being therefore negligible for small $s_0$ (as is the case here). The integral therefore reduces to:
\begin{equation}\label{lifetheuniverseandeverything}
\Phi_f = A\sqrt{2\pi} s_0 G(r_0) + \mathcal{O}(As_0^3) \; .
\end{equation}
Obtaining a proportionality of the norm of the complex field as follows:
\begin{equation}
|\Phi_f| \propto A s_0 \; .
\end{equation}
And given that the total boson number scales as $N\propto |\Phi_f|^2 $, the quadratic fit for the boson number is also expected. The previous behavior proves that even though varying the initial data parameters allows for a difference in the total bosons in the system, it unavoidably leads to the formation of a quasi-stationary compact core with exactly the same geometric properties.

\begin{figure} 
    \centering
    \begin{subfigure}[t]{0.47\textwidth}
        \includegraphics[width=\linewidth]{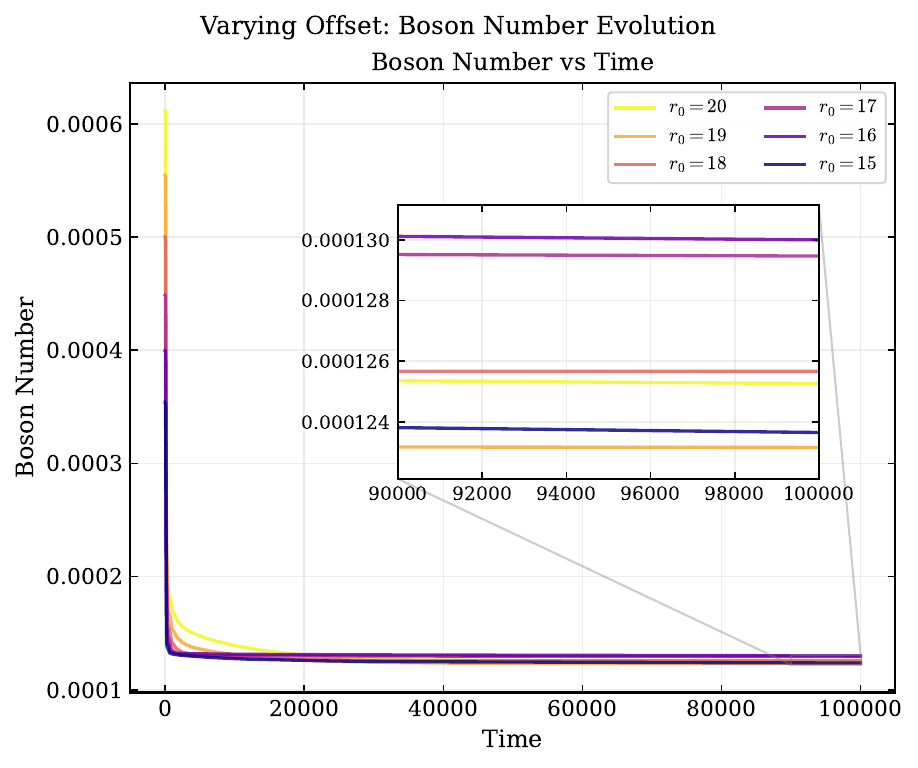}
    \end{subfigure}\hfill
    \begin{subfigure}[t]{0.47\textwidth}
        \includegraphics[width=\linewidth]{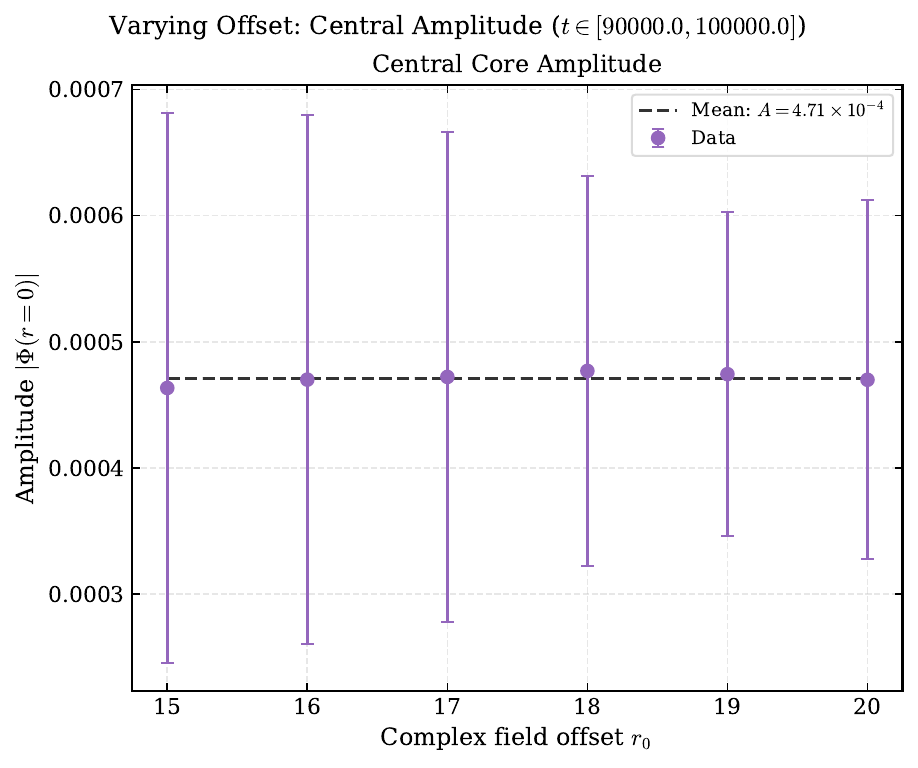}
    \end{subfigure}\hfill
    \caption{Boson number as functions of time (left), and averaged central norm of the complex field at late times (right), as functions of the offset of the initial pulse $r_0$ (while keeping $A$ and $s_0$ fixed).}
    \label{fig:Constant_Amplitude_With_Offset}
\end{figure}

Up until this point we considered the effects on the final amplitude and final boson number of the bosonic core while changing the  amplitude and width of the initial pulse.  Something interesting happens when we change instead the initial position of the pulse while leaving the amplitude and width fixed. Figure \ref{fig:Constant_Amplitude_With_Offset} shows the boson number and central norm of the complex field at late times for different values of $r_0$ while keeping both $A$ and $s_0$ fixed. As can be clearly seen from the figure, the final total boson number and final core norm are essentially independent of the position of initial pulse. This is a consequence of the so-called gravitational cooling: even though increasing $r_0$ increases the initial boson number, it also confers more kinetic energy as the pulse falls, allowing for the possibility of more bosons escaping the gravitational well of the star, eventually leading to the same properties of the final complex field core. 

\vspace{5mm}

In order to verify that the depletion of the bosonic core is physically driven by the gravitational cooling mechanism rather than spurious numerical dissipation, we may deduce the outward flux of the scalar field from the continuity equation: given the conserved Noether current $j^\mu$, we can expand the divergence in terms of the spacetime metric determinant $g$ as:
\begin{equation}
\frac{1}{\sqrt{-g}} \partial_\mu \left( \sqrt{-g} j^\mu \right) = 0 \quad 
\implies \quad
\partial_t \left( \sqrt{-g} \: j^t \right) + \partial_i \left( \sqrt{-g} \: j^i \right) = 0 \; ,
\end{equation}
where $\sqrt{-g} = \alpha \sqrt{\gamma} = \alpha \psi^6 \sqrt{A} B r^2 \sin\theta$. Integrating the continuity equation over a compact spherical volume $V$ of radius $r$, the first term represents the time evolution of the total enclosed boson number $N_B$:
\begin{equation}
    \frac{d}{dt} \int_V \sqrt{-g} \: j^t \, d^3x = \frac{d N_B}{dt} \; .
\end{equation}
On the other hand, applying Gauss's divergence theorem to the spatial divergence term, we find:
\begin{equation}
\frac{d N_B}{dt} = - \oint_{\partial V} \sqrt{-g} \: j^i  dS_i
= - \int_0^{2\pi} \int_0^\pi \alpha \psi^6 \sqrt{A} B r^2 \sin\theta \:j^r d\theta d\phi = - 4\pi r^2 \alpha \psi^6 \sqrt{A} B j^r \; .
\end{equation}

\begin{figure} 
    \centering
    \includegraphics[width=\linewidth]{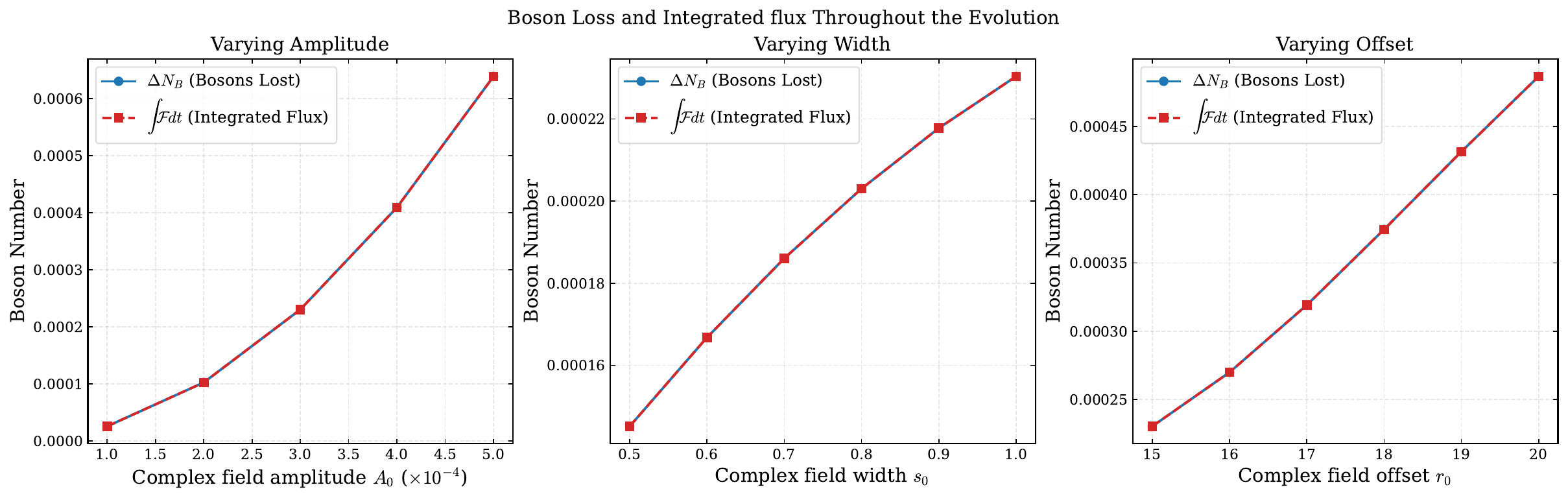}
    \caption{Boson loss vs total integrated flux as functions of the amplitude, width and offset of the initial gaussian profile. Unless otherwise specified, we take $A_\Phi=3\times10^{-4}$, $r_0=15$ and $s_0=1$. The flux was integrated from $t=0$ to $T=10^5$.}
    \label{fig:Boson_Loss_Grav_Cool}
\end{figure}

Therefore, the loss of bosons throughout the simulation should be given by the time integral of $ 4\pi r^2 \alpha \psi^6 \sqrt{A} B j^r $ at large radius over the entire evolution time.  We have performed such a test, fixing $r=50$ in order to be outside the volume where most of the complex field evolution takes place, and the results are as shown in Figure \ref{fig:Boson_Loss_Grav_Cool}. As can be seen from the figure, there is an excellent correspondence between the boson loss and the integrated flux over the $r=50$ sphere, meaning the lost bosonic mass precisely corresponds to the bosons lost through gravitational cooling in all our simulations (and showing also that our code does a very good job at conserving the total number of bosons).

\begin{figure} 
    \centering
    \includegraphics[width=\linewidth]{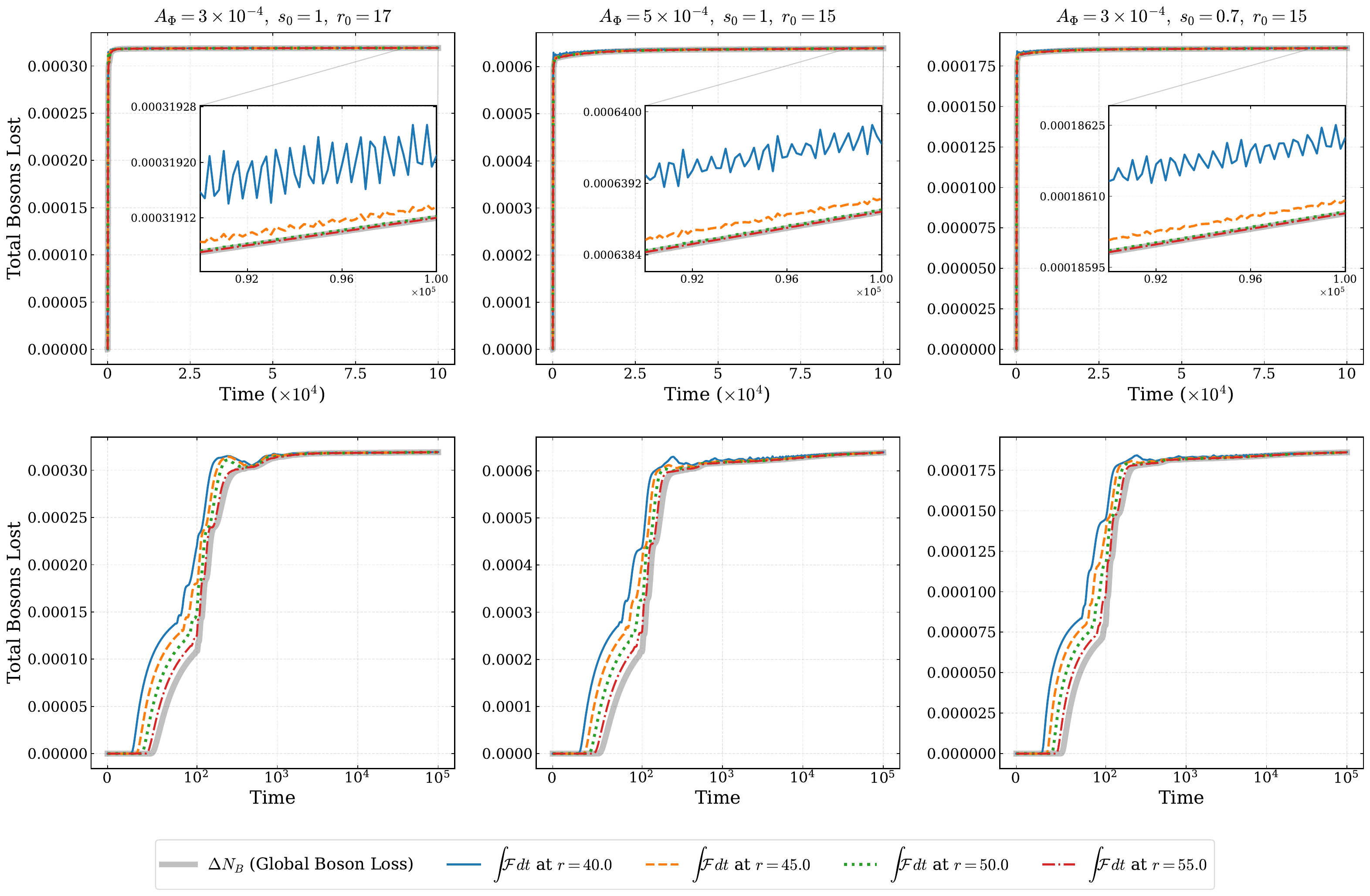}
    \caption{Boson loss vs total integrated flux as functions of time for three different initial setups (specified in the title of each plot), in both a linear scale (above) and a logarithmic scale (below), in order to correctly assess early times. Notice how the boson loss corresponds perfectly with the integrated flux at all times and all four radii.}
    \label{fig:Boson_Loss_Grav_Cool_diff_radii}
\end{figure}

Figure~\ref{fig:Boson_Loss_Grav_Cool} shows a comparison between the total change in boson number and the total integrated flux at the final time.  However, it is also interesting to show a comparison of the boson loss as a function of time. We have therefore performed the same analysis, but now showing boson loss as a function of time $t$, and integrated flux from $t=0$ to that same time $t$, looking for an overlap between both quantities throughout the evolution time. This was done at four different radii, $r\in\{40,45,50,55\}$, and representative results are shown in figure \ref{fig:Boson_Loss_Grav_Cool_diff_radii} (but the analysis was verified for all parameter sweeps in figures \ref{fig:Amplitude_Sweep_Summary}, \ref{fig:Width_Sweep_Summary} and \ref{fig:Constant_Amplitude_With_Offset}).

The upper plots in Figure~\ref{fig:Boson_Loss_Grav_Cool_diff_radii} have an expected phenomenology: the notorious loss at early times comes from the outgoing pulse emanating from our initial data, together with gravitational cooling from the inward pulse. However, the lower logarithmic plots are even more revealing in this matter (notice the clear delay in the flux at the different radii). Recall that the global boson loss is computed from the scalar field that has already escaped from the boundary of our computational domain, while the time-integrated flux is computed at fixed radii away from the boundary.  Nonetheless, once enough time passes to ensure complete gravitational binding of the scalar field into the TOV star gravitational well, specifically after $t \sim 500$ (remember the total simulation time is $10^5$), all time integrals converge to the same value, which corresponds to the total boson loss: in other words, all integrals compensate for the propagation delay once the system settles to a bound state, proving again that the gravitational cooling hypothesis holds for all times and all radii $r\geq 40$ (away from the complex core). Another interesting result is the noticeable variance of the $r=40$ curve in Figure~\ref{fig:Boson_Loss_Grav_Cool_diff_radii}, coming from the fact that such a sphere is quite close to the main volume where the TOV star and the complex field are interacting, therefore having both more outward flux characteristic of the asymptotic tail of complex fields, and more inward flux due to the gravitational pull, resulting in an interplay of bosons both leaving and going back into the sphere.

However, it is reasonable to ponder what the dependence in $r_0$ is for early times, when gravitational cooling has yet to occur and the field has not yet concentrated in the core of the TOV star. Having shown that $\Phi_f(s_0) \approx A\sqrt{2\pi} s_0 G(r_0)$, one is left to analyze how the function $G(r)$ behaves when evaluated at $r_0$.

In order to do so, we will proceed heuristically, noting that a rigorous analytical scaling law for the offset at early times is beyond the scope of this work and is particularly challenging to obtain, given the vastly dynamic behavior of the field at those times. Remember that as the Klein--Gordon equation is self-adjoint \cite{FINSTER2020103561}, its solutions form a complete and mutually orthogonal basis \cite{arfken2013mathematical} under a particular inner product in curved spacetime. Since we are working on a globally hyperbolic spacetime, this inner product is defined as \cite{Hollands_2015}:
\begin{equation}
\bk{\phi_1}{\phi_2}_{KG} = i \int_\Sigma d\Sigma\, \big( \bar{\phi}_1 \, n^\mu \partial_\mu \phi_2 - n^\mu \partial_\mu\bar{\phi}_1 \, \phi_2 \big) \; ,
\end{equation}
where $d\Sigma=\sqrt{\gamma}\,d^3x$ is the proper volume element of the space-like hypersurface $\Sigma_t$. Given that in our coordinates we have $n^\mu\partial_\mu=\alpha^{-1}\partial_t$, the former inner product becomes:
\begin{equation}\label{inner}
\bk{\phi_1}{\phi_2}_{KG} = i \int d^3x  \, \frac{\sqrt{\gamma}}{\alpha} \big( \bar{\phi}_1 \, \partial_t \phi_2 - \partial_t \bar{\phi}_1 \, \phi_2 \big) \: .
\end{equation}
This specific inner product is defined such as to be conserved at all times in globally hyperbolic spacetimes, given that $\nabla_\mu j^\mu=0$.

The orthogonal-basis property aforementioned allows any arbitrary configuration, including our initial data and a given subsequent scalar field profile $\phi(t,r)$, to be decomposed into a multi-frequency linear superposition of these fundamental modes $\{\zeta_n(t,r)= \xi_n (r)e^{-i\omega_nt} \}_{n\in \mathbb{N}}$ fulfilling $\bk{\zeta_i}{\zeta_j}=\pm\delta_{i,j}$ (the plus-minus sign from the lack of positive-definiteness of our product even in Minkowski spacetime), in other words, we can write:
\begin{equation}\label{generalform}
\phi(t,r) = \sum_{n} C_n \xi_n(r) e^{-i\omega_nt} \; ,
\end{equation}
as was argued in \cite{Lazarte:2025}. However, as already shown in Figure \ref{fig:Freq_vs_Mass}, the dominant frequency at all times for all configurations is given by $\omega \simeq m$, so that we will approximately have:
\begin{equation}\label{firstapprox}
\phi(t,r) \approx e^{-imt} \sum_{n} C_n \xi_n(r) \; .
\end{equation}
This is particularly useful. Given that, for a fixed bosonic mass for both $\phi_2\approx e^{-imt} f_2$ and $\phi_1\approx e^{-imt} f_1$, with $f_1$ and $f_2$ the purely spatial factorized parts of both fields, we will have $\partial_t\phi_2=-im\,f_2e^{-imt}$ and $\partial_t\bar{\phi}_1=im\,\bar{f}_1e^{imt}$. The inner product shown in eq. \ref{inner} then reduces to:
\begin{equation}\label{innersimplified}
\bk{\phi_1}{\phi_2}_{KG} = 2m\int d^3x \, \frac{\sqrt{\gamma}}{\alpha} \, \bar{f}_1f_2
= 2 m \, \bk{f_1}{f_2}_{space} \propto \bk{f_1}{f_2}_{space} \; ,
\end{equation}
with $\bk{f_1}{f_2}_{space} := \int d^3x\,(\sqrt{\gamma}/\alpha)\,\bar{f}_1f_2$ (from hereafter we will denote $\bk{.}{.}_{space}$ simply as $\bk{.}{.}$ for the sake of simplicity). It is critical to note that this new spatial inner product in general will not be time independent, but as a rule of thumb and for extremely small time windows it could be taken as approximately constant, which is especially true given that our TOV star initial data is, by itself, in equilibrium. As this is an analysis for early times, we will assume this is the case.

Notice as well that the spatial inner product evidently inherits the orthonormality from eq.~\ref{inner}, but it is now positive-definite (it is mathematically equivalent to the quantum-mechanical Hilbert space inner product, except for the geometric terms which act as weight functions). As a consequence of this inherited positive-definite orthonormality, our initial scalar field fulfills $\phi_0 \equiv \phi(0,r)=\sum_n C_n\xi_n(r)$ where $C_n$ will be given as:
\begin{equation}\label{coeffs}
C_n \approx \bk{\xi_n} {\phi_0} \; ,
\end{equation}
with $\gamma$ and $\alpha$ taken from an early and narrow time window.

Now, while the scalar field begins to accrete onto the TOV star, one mode resonates with the system much more intensely than the others, given the dispersion of scattering modes. In other words, remember that the quasi-bound states that are to form a bosonic core inside the TOV star are precisely those states that do not have the energy to escape the gravitational well produced by the star. This is particularly true for the least energetic mode that sits at the bottom of the gravity well behind a tall energy barrier, whereas the remaining modes will be more energetic, to the extent of making the vast majority of eigenstates sit closer to the top of the well where the barrier is both lower and narrower, which in turn makes it easier to tunnel through it and radiate away to spatial infinity. This line of reasoning would make eq.~\ref{firstapprox} reduce to $\phi(t,r)\sim e^{-imt}C_k\xi_k(r)$ for a particular $k \in \mathbb{N}$, where the energy of the state $\ket{\xi_k}$ fulfills $E_k=\inf_{i \in \mathbb{N}}\{E_i\}$. Here we are mainly interested in scaling laws, so it suffices to say that $C_k\xi_k(0)\propto C_k$, making it  reasonable to estimate the central amplitude of the complex field for very early times as $\Phi_f(t)\propto C_k\approx \bk{\xi_k}{\phi_0}$ (the approximation comes from eq. \ref{coeffs}). Consequently, to determine a (particularly coarse) estimation of amplitude of the early-time scalar field $\Phi_f$ we can  project the initial state $\phi_0(r)$ directly onto the fundamental mode $\xi(r)$ using the inner product \ref{innersimplified}:
\begin{equation}\label{integral}
\Phi_f \propto \int \bar{\xi}(r) \phi_0(r) \frac{\sqrt{\gamma}}{\alpha} d^3x
= 4 \pi \int_0^\infty \frac{1}{\alpha(r)} \,\bar{\xi}(r) \phi_0(r) \psi^6(r) \sqrt{A(r)} B(r) r^2 dr\; .
\end{equation}
As mentioned before, remember that $\alpha$ and $\gamma$ are also functions of time, and we are only taking them as constant for early and narrow time windows. As $\Phi_f = \int_0^\infty G(r)\phi_0(r)dr$ (confront eq.~\ref{scale}), we immediately get:
\begin{equation}\label{kernel}
G(r) \sim \frac{4\pi r^2 \psi^6(r) \sqrt{A(r)} B(r) \bar{\xi}(r)}{\alpha(r)} \; .
\end{equation}

On the other hand, during early times much of the complex field has not accreted into the TOV star making it evolve in a nearly-flat spacetime, so we can coarsely approximate $\psi^6(r)\sqrt{A(r)}B(r)/\alpha(r) \approx 1$. Furthermore, we must account for the asymptotic behavior of the physical mode $\xi(r)$, which can be found from eq. \ref{eigenequation}, where substituting the trial function $\xi(r)=u(r)/r$ one finds $u(r)=Ae^{\kappa r}+Be^{-\kappa r}$, therefore making $\xi(r_0)$ behave like a Yukawa-type field \cite{Halzen:1984mc}:
\begin{equation}
\xi(r_0) \approx C \frac{e^{-\kappa r_0}}{r_0}, \qquad
\kappa := \sqrt{m^2 - \omega^2} \; .
\end{equation}

We should notice that the full profile of this solution diverges at $r=0$, but as we are only looking for approximations to scaling laws, one can assume the former solution as valid in the outer tail of the scalar field. This is enough, as the objective is to analyze the behavior of $G(r)$ at $r=r_0$ and not at $r=0$. As argued before, $\omega \approx m$, meaning the exponential suppression parameter is such that $\kappa = \sqrt{m^2 - \omega^2} \approx 0$, thus:
\begin{equation}
\xi(r_0) \approx \frac{C}{r_0}\; .
\end{equation}
Substituting this asymptotic profile and the flat-space limit into eq. \ref{kernel}, we find that:
\begin{equation}
G(r_0) \sim 4\pi r_0^2 \left( \frac{C}{r_0} \right) = 4\pi C  r_0 \; .
\end{equation}
We finally obtain the following dependence for early times, given what we found in eq. \ref{lifetheuniverseandeverything}:
\begin{equation}
|\Phi_f(A, s_0, r_0)| \propto A s_0 r_0 \; .
\end{equation}
Making the total boson number be proportional to $r_0^2$.

\begin{figure} 
    \centering
    \includegraphics[width=\linewidth]{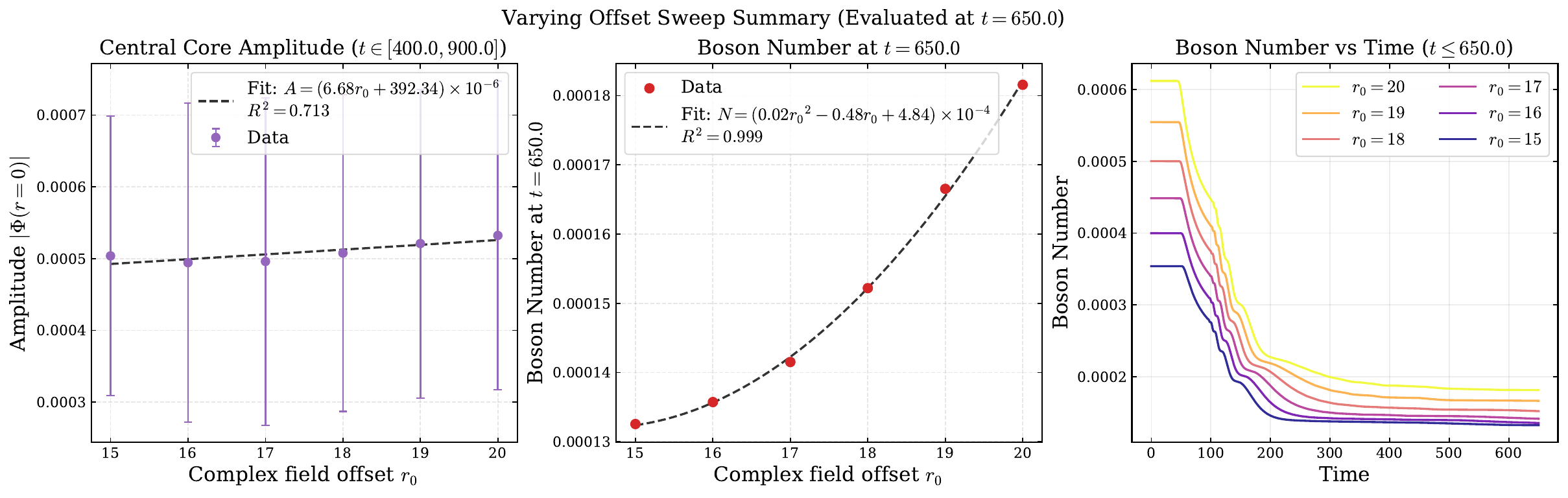}
    \caption{Averaged central value of the complex scalar field in the early time window of the simulations varying the initial offset (left); latest boson number as a function of initial offset (center); and total boson number as functions of time (right). In this case we take $A_\Phi=3\times10^{-4}$ and $s_0=1$. Remember the error bars are the standard deviation of the scalar field amplitudes over the selected time window, thus producing significant variability at early times.}
    \label{fig:Offset_Sweep_Sumary_Early}
\end{figure}

The above analysis was also corroborated numerically, but with several considerations: first, as we are assessing early times, the variability in the scalar field profiles is even more noticeable than at $T=10^5$, making the central core amplitudes extraordinarily chaotic (even though the boson number itself is conserved); second, as a result of making the analysis right at the beginning of the simulation, we have scarse numerical data (we used an output of 1 central amplitude every code time unit) in order to make a precise statistical analyses of the field profiles. As a result of these limitations, we chose to use $t=650$ as the time under analysis for the boson number in the simulation, and a window of 250 time units before and after that time to average the central amplitude of the field, in order to have enough data for statistical significance to show the linear dependence (500 profiles, however chaotic), while at the same time still being well before the gravitational cooling. The choice of 650 time units stems comes from the fact that the first 400 time units are the moment in which most of the field escapes to infinity, including an outgoing initial pulse, rendering those early times unreliable in order to assess the truly initial configuration of the bounded bosons within the TOV star. The results of this analyses are shown in Figure \ref{fig:Offset_Sweep_Sumary_Early}.

\section{Conclusions}\label{conclusions}

In this study we have presented long-term numerical relativity simulations of a fermion-boson system under minimal coupling, modeling a TOV star admixed with an accreting massive complex scalar field shell acting as a bosonic dark matter candidate, tracking the dynamical evolution of the system in order to look for gravitational synchronization (first discussed in \cite{Lazarte:2025}) and study the quasi-stationary final states of the bosonic field to investigate the formation of a bosonic core. This was done by evolving the full system consistently, using an ideal gas equation for the TOV star, as well as evolving the Klein--Gordon equation in curved spacetime for the complex field in spherical symmetry. In order to prove that the hydrodynamic dynamical evolution code was adequate, we first evolved the fluid without any additional scalar field, and verified that the oscillation frequencies reproduced previous results in Ref.~\cite{Font:2002}.

Our analysis proved that the scalar field falls into the gravitational potential well produced by the TOV star, in particular suggesting the formation of a distinct bosonic core gravitationally coupled to the TOV star. Additionally, the mass of the bosons proved to have a considerable impact on the morphology of such a core, particularly in the fact that the positions of the peaks scale with $1/m$, mirroring the behavior of the reduced Compton wavelength \cite{ktdz-dhjp}, while their amplitudes scale with $m^{3/2}$, as expected from a theoretical approximation given the conservation of boson number. Additionally, through the mechanism of gravitational cooling and scattering, we proved that the system dissipates excess kinetic energy and completely sheds the geometric memory of the initial pulse's macroscopic offset, thus resulting invariably in the same quasi-stationary state. We quantitatively verified this by both confirming that the total boson loss perfectly matches the integrated scalar field flux across a spherical shell throughout the whole evolution time, and that this does not depend on the radius of the spherical shell. The resulting core amplitude scales strictly linearly with the initial pulse width and height, effectively decoupling the final stable state from arbitrary initial spatial configurations. As a consequence, boson number also scales with the pulse width and height, though in a quadratic trend. However, we also established that during early times, prior to the onset of significant gravitational cooling, the core amplitude also scales linearly with the initial macroscopic offset, leading again to a quadratic dependence for the boson number.

Furthermore, the Fourier analysis of the late-time configurations revealed a clear gravitational synchronization between the fermionic fluid and the bosonic field as shown in \cite{Lazarte:2025}, that is to say, the central density of the TOV star and the scalar field amplitude oscillate with shared, persistent frequencies. In that sense, we also proved a linear scaling for the fundamental oscillation frequency, $f_{\text{peak}} \approx m / 2\pi$ in geometrized units for flat spacetime, and a linear trend as well, though with a smaller slope, $f_{\text{peak}}=28.8~\text{kHz}\cdot m$, in full general relativity, as shown both in this study and suggested by the results in \cite{Lazarte:2025}.

Generally speaking, these results highlight how the microscopic properties of the scalar field, namely its mass, and in consequence its Compton wavelength, macroscopically dictate the formation of a bosonic core inside a TOV star even when the scalar field is not initially centered inside it, as slight geometric perturbations invariably lead to the same core formation, even if its density changes. The predictable frequency shifts and amplitude scaling laws derived herein provide robust theoretical expectations that could inform future multi-messenger searches for bosonic dark matter in extreme astrophysical environments \cite{Di_Giovanni_2022_new}, even in less idealized cases of spatial overlapping between compact objects and dark matter.


\acknowledgements

The authors wish to thank Miguel Bezares, Carlos Joaquin, Yahir Mio and Maribel Hernandez for many useful discussions and comments.


\appendix


\section{Numerical Convergence}
\label{sec:Convergence}

\begin{figure} 
    \centering
    \includegraphics[width=0.8\linewidth]{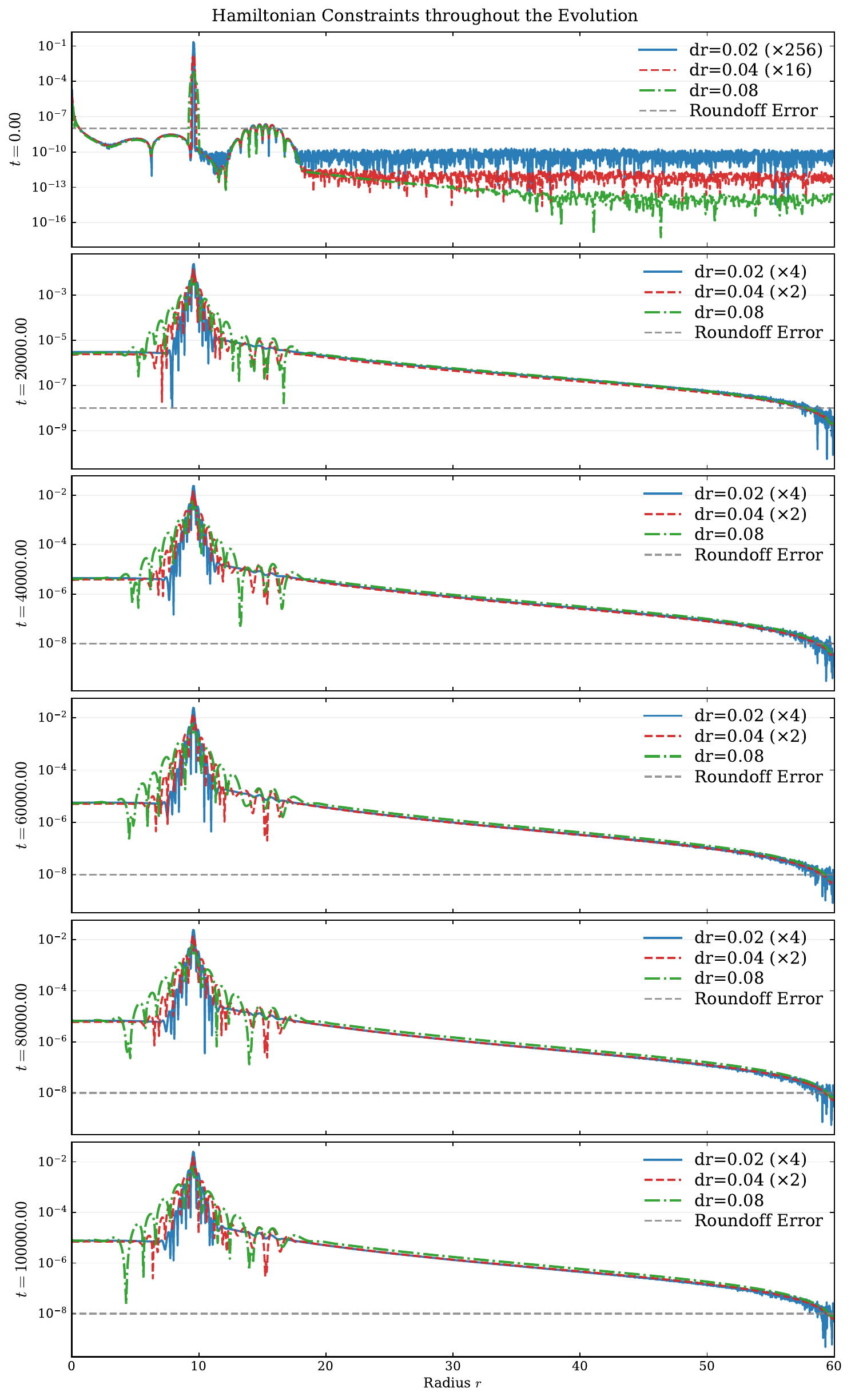}
    \caption{Hamiltonian Constraint for the evolution with $m=1$, $A_\Phi=5\times 10^{-4}$, $s_0=1$, $r_0=15$. At late times the plots were rescaled by factor of 2 in order to prove first-order convergence.  On the other hand, at $t=0$ (top panel) we rescaled by factors of 16 to show fourth order convergence.}
    \label{fig:Hamiltonian_Constraint}
\end{figure}

In order to check for the convergence of the numerical methods employed in the code, the same initial data for each TOV star-complex field configuration was evolved with half the resolution in both space and time (that is, doubling the grid steps), in particular using $1500$ spatial steps of size $ \Delta r=0.04$ and $5\times 10^6$ time steps of size $ \Delta t=0.02$, so that the same computational domain could be analyzed. The same was done halving again the resolution, with $ \Delta r=0.08$, $750$ spatial steps, and $2.5\times 10^6$  time steps of size $,\Delta t=0.04$. Subsequently, the Hamiltonian constraints were overlaid for 6 different times equally spaced throughout the evolution in order to prove that the convergence was maintained throughout the whole simulation. As an example, in Figure \ref{fig:Hamiltonian_Constraint} we show the Hamiltonian constraint convergence for the evolution with $m=1$, $A_\Phi=5\times 10^{-4}$, $s_0=1$, $r_0=15$. The fact that the three resolutions overlap when rescaled, and that the spike at the TOV star boundary is narrower with increased resolution proves adequate convergence. 

We find first order convergence at late times, even though our code is fourth order.  This is caused by the large gradients at the surface of the TOV star, as well as the artificial atmosphere used in the outer regions. On the other hand, for the initial data (top panel of the figure), we do find
fourth order convergence as expected.







\section{Geometrized to SI unit conversions}
\label{sec:Unit_Conversions}

The numerical simulations are performed in geometrized units such that $G = c = M_\odot = 1$, with $M_\odot$ the solar mass. One unit of mass, length and time in our code then corresponds to the following values in SI units:
\begin{align}
M_{\text{SI}} &= M_\odot  \approx 1.989 \times 10^{30} \text{ kg} \\
L_{\text{SI}} &= M_\odot  \left(\frac{G}{c^2}\right) \approx 1.477 \text{ km} \\
T_{\text{SI}} &= M_\odot  \left(\frac{G}{c^3}\right) \approx 4.926 \times 10^{-6} \text{ s}
\end{align}

For the complex scalar field we have also taken $\hbar = 1$ in the Klein--Gordon equation. A value of the boson mass parameter $m=1$ in our code corresponds to a mass in SI units given by:
\begin{equation}
m_{\text{SI}} =  \frac{\hbar c}{G M_\odot}  \approx  1.3363 \times 10^{-10} \frac{\text{eV}}{c^2}
\end{equation}


\bibliographystyle{apsrev4-1}
\bibliography{references}


\end{document}